\documentclass[reprint,nofootinbib,preprintnumbers]{revtex4-2}

\usepackage{amsfonts,amsmath}
\usepackage[colorlinks=true,linkcolor=red,citecolor=blue]{hyperref}
\usepackage[parfill]{parskip}
\usepackage{orcidlink}
\usepackage{subcaption}
\usepackage{booktabs}
\usepackage{graphicx}
\usepackage{float}
\usepackage{bm}

\usepackage{orcidlink}

\newcommand{\be}{\begin{eqnarray}}
\newcommand{\ee}{\end{eqnarray}}
\newcommand{\ba}{\begin{array}}
\newcommand{\ea}{\end{array}}

\newcommand{\nn}{\nonumber}

\newcommand{\bi}{\begin{itemize}}
\newcommand{\ei}{\end{itemize}}

\begin{document}

\title{Timelike Compton Scattering on a virtual pion target}

\author{Maxime Defurne \orcidlink{0000-0003-0458-0500}}
\affiliation{University of Glasgow, Glasgow G12 8QQ, United Kingdom}
\author{Bernard Pire \orcidlink{0000-0003-4882-7800}}
\affiliation{Centre de Physique Th\'eorique, CNRS, \'Ecole polytechnique, Institut Polytechnique de Paris,  Palaiseau, France}
\author{Kirill M. Semenov-Tian-Shansky \orcidlink{0000-0001-8159-0900}}
\affiliation{NRC ``Kurchatov Institute''-PNPI, Gatchina 188300, Russia}

\begin{abstract}
We investigate timelike Compton scattering (TCS) on a quasi-real charged pion through the Sullivan-type reaction 
$\gamma p\to n\pi^+\ell^+\ell^-$. 
We identify the kinematical regime in which the one-pion-exchange approximation and QCD collinear factorization allow the reaction to be described in terms of pion generalized parton distributions (GPDs). We derive the contributions of the Bethe-Heitler and leading-twist TCS mechanisms, as well as their interference, to the differential cross section. Particular attention is paid to the charge asymmetry in the lepton angular distribution, which provides access to the real part of the pion timelike Compton form factor. We demonstrate the sensitivity of this observable to the quark and gluon structure of the pion. Monte Carlo feasibility studies for the GlueX experiment at Jefferson Lab and the future Electron-Ion Collider reveal promising prospects for measuring this asymmetry and discriminating between pion GPD models. We discuss the impact of detector acceptance, competing nucleon resonance production mechanisms, and possible experimental tests of the validity of the Sullivan approximation. Combined studies of timelike and deeply virtual Compton scattering off a virtual pion target provide complementary access to pion GPDs and offer a nontrivial test of their universality within the QCD collinear factorization framework.

\end{abstract}

\maketitle



\section{Introduction}
Pions 
are the lightest hadronic bound states and are identified with the pseudo-Goldstone bosons of spontaneous chiral symmetry breaking (S$\chi$SB).
S$\chi$SB is widely considered to be the key organizing mechanism of low-energy QCD, see {\it e.g.} \cite{Diakonov:2002fq} for an overview. 
Therefore, the internal quark-gluon structure of pions provides a direct probe of how chiral symmetry breaking is realized in QCD and offers fundamental insights into the underlying dynamics of hadron structure.

The modern tomographic program of studying nucleon structure aims to achieve a multi-dimensional investigation of the parton dynamics within nucleons through
hard exclusive reactions, see {\it e.g.} \cite{Diehl:2023nmm,Boer:2025ixc,Lorce:2025aqp}. In this context, QCD collinear factorization enables the extraction of generalized parton distributions (GPDs) and related
nonperturbative quantities from observables of hard exclusive reactions, such as deeply virtual Compton scattering (DVCS) and
hard exclusive meson electroproduction (DVMP). This approach also provides access to the nucleon matrix elements of the QCD energy-momentum 
tensor, often referred to as nucleon gravitational form factors (GFFs). GFFs encodes the fundamental mechanical properties of the 
hadronic medium inside nucleons, see Ref.~\cite{Burkert:2023wzr} for a review.
Extending this program to pions is particularly compelling.
The theoretical description of photon leptoproduction off pion targets within the QCD collinear factorization framework has been developed in detail
in Refs.~\cite{Belitsky:2000vk,Belitsky:2008bz}.
However, the lack of free pion targets at high energies
requires indirect methods. A natural approach is the so-called Sullivan-type \cite{Sullivan:1971kd} reaction
$ep \to e' \gamma \pi^+ n$,
in which a nucleon serves as a source of a quasi-on-shell pion via one-pion exchange. This reaction allows for tagged measurements 
of DVCS off a pion to access pion structure
encoded in pion GPDs in a controlled kinematic regime \cite{Amrath:2008vx}. 
Recent feasibility studies for the kinematical 
conditions anticipated at the future electron–ion collider indicate 
\cite{Aguilar:2019teb,Chavez:2021koz,Chavez:2022tkf}
that this reaction may be measurable at the EIC and EicC, 
potentially providing direct access to pion GPDs, 
albeit subject to the well-known caveats associated with the off-shellness of the pion in the Sullivan process
\cite{Broniowski:2022iip,Shastry:2023fnc}.
Moreover, as argued in \cite{Hatta:2025ryj}, 
the near-threshold 
$\phi$-meson and $J/\psi$ production through the Sullivan-type 
reactions  $ep \to e' \phi \pi^+ n$ and  $ep \to e' J/\psi \pi^+ n$ can allow to
directly study  gluon GFF of the pion.

A conceptually important step is the
extension  from DVCS 
$\gamma^* h \to \gamma h$
to the complementary process, time like Compton scattering (TCS),
$\gamma h \to \gamma^* h \to \ell^+ \ell^- h$ 
\cite{Berger:2001xd}.
Analyticity and crossing symmetry imply that the same GPDs describing DVCS also govern TCS.
The difference between the two processes resides in the analytic continuation of the hard coefficient functions from
space like to time like domain.
These space-to-time like relations have been worked out at next-to-leading order (NLO) for Compton scattering  
\cite{Pire:2011st}.
They exhibit  characteristic patterns 
that vary between the space like and time like regimes.
A simultaneous description of DVCS and TCS using the same set of GPDs, therefore, constitutes a highly non-trivial test of the universality of the 
QCD collinear factorization framework for hard exclusive reactions and provides important validation of the hadronic 
structure information extracted from such processes.
From the experimental perspective, the first measurements of TCS on the proton at Jefferson Lab 
\cite{CLAS:2021lky} have demonstrated the feasibility of accessing
this channel and have opened the way for combined DVCS/TCS analyses~\cite{Alvarado:2026ggy}.
For a spin-$0$ target a detailed study of the LO TCS elaborating the kinematic twist-$3$ and $4$ corrections
was presented in Ref.~\cite{Martinez-Fernandez:2025gub}. The case of the deuterium target has been discussed in~\cite{Han:2026ied}.

In this paper we study timelike Compton scattering on a $\pi$ meson and its use in the reaction $\gamma(q)+p(p_N)  \to  n(p'_N) + (\pi^+ \gamma)(p_{\gamma \pi}) $ in the kinematics where the $p\to n$ transition can be approximated by a quasi real $\pi$ meson exchange. We show that this reaction nicely complements the previously discussed DVCS reaction and allows to discriminate between various models for the chiral even leading twist pion GPD~\footnote{Let us remind the reader that spacelike or timelike Compton scattering amplitudes are only sensitive to the charge conjugation even part of the quark GPDs. Accessing their charge conjugation odd part necessitates to study other reactions~\cite{Boussarie:2016qop, Pedrak:2017cpp,Pedrak:2020mfm,Grocholski:2021man,Grocholski:2022rqj}}. We study the experimental feasibility of this experiment both at medium photon energy in the JLab 12 facility and at higher energy with electron-nuclei colliders such as the EIC project.

The paper is organized as follows. In Section \ref{Sec_Kinematics} we present the detailed kinematics which allow to consider the reaction as a Sullivan process. In Section \ref{Sec_3}, we calculate the scattering amplitude. In Section \ref{Statistics and observables} we calculate cross-sections and observables and discuss the feasibility of our study both at medium and high photon energies. We give our conclusions in Section \ref{Conclusions}.

\section{  Forward 
collinear kinematics and the Sullivan approximation}
\label{Sec_Kinematics}

\begin{figure}[h]
 \includegraphics[height=0.25\textwidth]{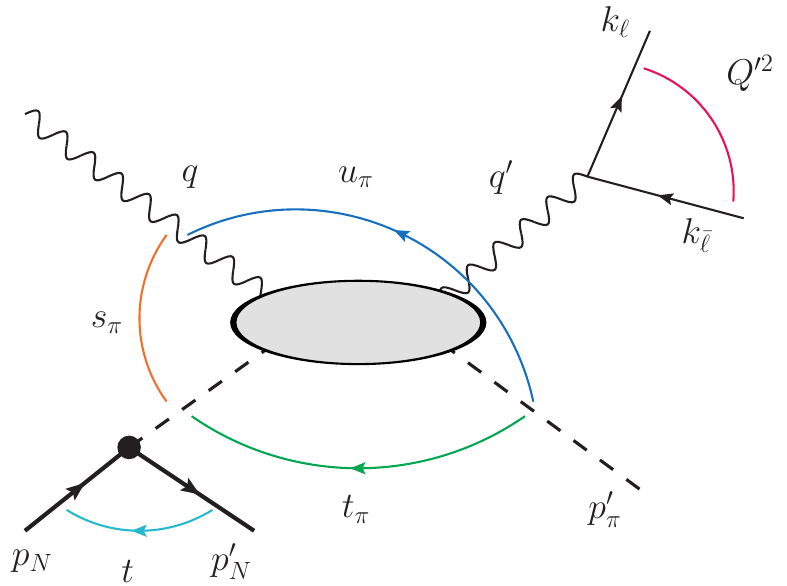}  
                \caption{Kinematics of time like Compton scattering in a  Sullivan-type reaction (\ref{Sullivan_process}).}
\label{Fig_Sullivan_mech}
\end{figure}

Let us consider in details the kinematics of the lepton pair production reaction $\gamma p \to n \pi^+ \ell \bar{\ell}$. 
We assume the Sullivan-type reaction mechanism and consider the sequence of reaction stages depicted in Fig.~\ref{Fig_Sullivan_mech}:
\begin{eqnarray}
\gamma(q)+p(p_N) & \to & n(p'_N) + (\pi^+ \gamma)(p_{\gamma \pi}) \nonumber \\ 
&\to & n(p'_N)+ \pi^+ (p'_\pi) +\gamma^*(q') \nonumber \\ & \to &  n(p'_N)+ \pi^+ (p'_\pi) + \ell(k_\ell)+ \bar{\ell}(k_{\bar{\ell}}).
    \label{Sullivan_process}
\end{eqnarray}
Our goal is to identify the kinematical regimes in which the reaction (\ref{Sullivan_process}) can probe TCS off a quasi-real pion target within the collinear factorization framework.

We denote the
four-momenta of the virtual pion and virtual photon as
\be
p_\pi=p'_N-p_N; \ \ q' =k_\ell+k_{\bar{\ell}}, 
\ee
and define the four-momenta of the $\gamma p$ and $\gamma \pi$ subsystems and the $t$-channel and $u$-channel momentum
transfers for the $\gamma \pi \to \gamma^* \pi'$ subprocess
\begin{eqnarray}
  p_{\gamma p}&=&q+p_N; \nn \\  
  p_{\gamma \pi}&=&p_\pi+q; \nn \\ 
  \Delta^t_{\pi}&=&p'_\pi-p_\pi; \nn \\ 
  \Delta^u_{\pi}&=&p'_\pi-q. 
\end{eqnarray}
We employ the conventional kinematical variables 
\begin{eqnarray}
&& W^2  \equiv  p_{\gamma p}^2= (q+p_N)^2; \nn \\ &&
 t=(p'_N-p_N)^2; \nn \\ &&
 Q'^2  \equiv q'^{2}=(k_\ell+k_{\bar{\ell}})^2. 
\end{eqnarray}

The $\gamma \pi \to \gamma^* \pi'$ subprocess is described with the set of  invariant variables
\begin{eqnarray}
s_\pi&=&(p_\pi+q)^2 \equiv p_{\gamma \pi}^2; \nn \\
t_\pi &=& (p'_\pi-p_\pi)^2  \equiv  {\Delta^t_{\pi}}^2; \nn \\ 
u_\pi&=&(p'_\pi-q)^2 \equiv{\Delta^u_{\pi}}^2; 
\label{Def_Mand_pion}
\end{eqnarray}
satisfying
\be
s_\pi+t_\pi+u_\pi=t+m_\pi^2+Q'^2.
\label{Mand}
\ee

\begin{figure}[t]
\begin{center}
 \includegraphics[height=0.15\textwidth]{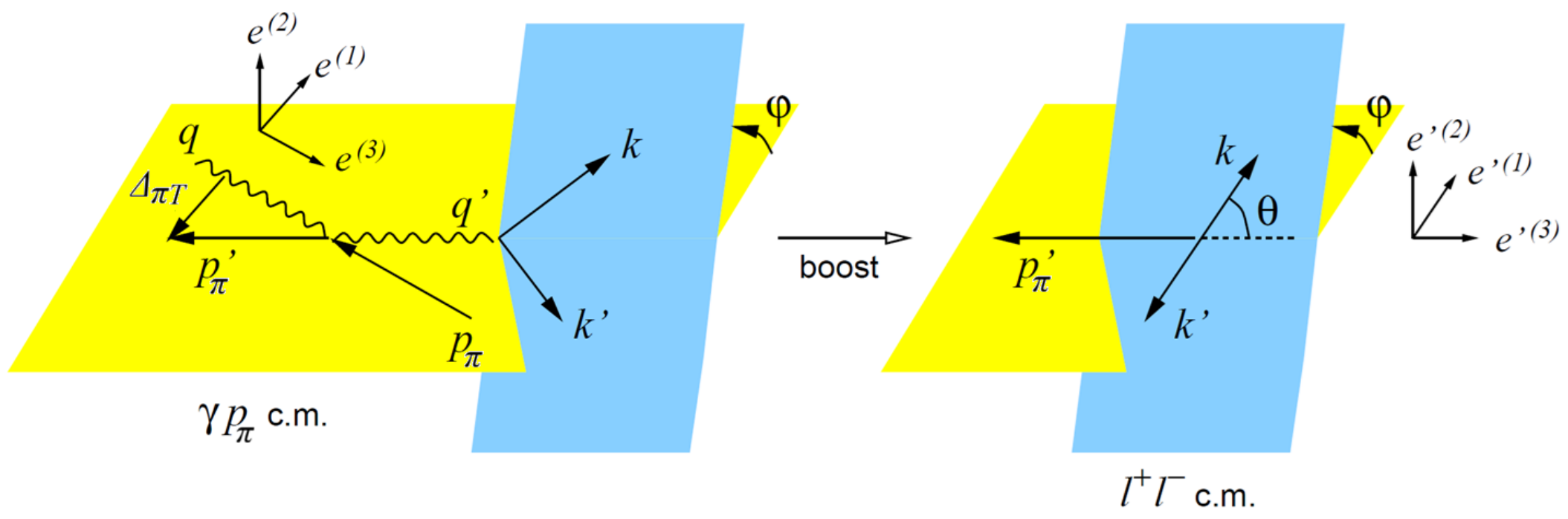}
 \end{center}
                \caption{Kinematical variables and coordinate axes in the $\gamma \pi$ and $\ell^+ \ell^-$ center of mass frames.}
\label{fig:KinBoost}
\end{figure}

The 
$\gamma \pi \to \gamma^* \pi'$ 
subprocess is 
conveniently described in the $\gamma \pi$ center-of-momentum system (CMS),
see Fig.~\ref{fig:KinBoost}.  In this frame, we employ a basis with the $z$-axis aligned with the vector $\vec{q}$. 

The cosine of the pion scattering angle in this frame is related to the invariant momentum transfer 
$t_\pi$, (\ref{Def_Mand_pion}):
\be
\cos \theta_{\pi}^*= \frac{s_\pi(s_\pi-Q'^2-m_\pi^2-t+2 t_\pi)-Q'^2 t+m_\pi^2 t}{\lambda^{1/2}(s_\pi,Q'^2,m_\pi^2) (s_\pi-t)}.
\label{Expr_cos}
\ee
The threshold values $t_\pi=t_\pi^\pm$, Eq.~(\ref{t_pi_threshold}),
correspond, respectively, to exactly-forward $\cos \theta_{\pi}^*=1$ and exactly backward $\cos \theta_{\pi}^*=-1$ scattering in 
the $\gamma \pi$ CMS.

Also, by defining $\Delta_{\pi T}$ as the $x$-component of $\Delta_{\pi}=p_\pi'-p_\pi$ we 
express
\be
\sin \theta_{\pi}^*= \frac{2 |\Delta_{\pi T}| \sqrt{s_\pi}}{\lambda^{1/2}(s_\pi,Q'^2,m_\pi^2)},
\label{Expr_sin}
\ee
which is the analogue of Eq.~(12) of Ref.~\cite{Berger:2001xd}.

In order to specify the kinematical regime in which the $\gamma \pi \to \gamma^* \pi'$ subproccess admits a description within the collinear factorization framework in terms of pion GPDs, following Ref.~\cite{Diehl:2007jb} we introduce the analogue of the Bjorken variable
\be
\tau_\pi=\frac{Q^{\prime 2}}{2 p_\pi \cdot q}=\frac{Q^{\prime 2}}{s_\pi-t}
\ee
and the variable
\be
\tau=\frac{Q^{\prime 2}}{2 p_N \cdot q}=\frac{Q^{\prime 2}}{p_{ \gamma \pi}^2-m_N^2}.
\ee
We will focus on the generalized Bjorken limit, in which $p_{\gamma \pi}^2$, $s_\pi$ and $Q'^2$ are large; the Bjorken-like variables $\tau$ and $\tau_\pi$ are kept fixed; 
the invariant momentum transfer $|t|$ is small enough to ensure the validity of the
one-pion-exchange approximation (see discussion below). 
The invariant $t_\pi$
is also set to be of hadronic mass scale and close to the
threshold value 
$t_\pi \sim t_\pi^+$, corresponding to the final state pion, $\pi'$, produced in the forward direction in the $\gamma \pi$ CMS.
In this forward kinematical regime the hard $\gamma \pi \to \gamma^* \pi'$ subprocess can be described within the collinear factorization framework  in terms of pion GPDs. 

A complementary, so-called backward, kinematical regime, in which rather
$u_\pi$ is of hadronic mass scale and the
$\gamma \pi \to \gamma^* \pi'$
subprocess can be described in terms of pion-to-photon
transition distribution amplitudes (TDAs)
\cite{Pire:2004ie,Castro:2025rpx}, will be addressed elsewhere \cite{Pire:bkwTCS}.

The $\gamma^*$
decay into a lepton pair is described in the CMS of the lepton pair, see Fig.~\ref{fig:KinBoost}.  In this frame, we employ a basis with the $z''$-axis aligned with the vector $-\vec{p}'_\pi$ and introduce lepton production polar and azimuthal angles $\theta_\ell^{**}$ and $\varphi_\ell^{**}$ to parametrize the leptonic momenta $k_\ell$, $k_{\bar{\ell}}$, cf. Eq.~(\ref{Param_k_ell}). A summary of the relevant momenta in this frame is presented in Appendix~\ref{App_B}.

The details of the 4-body invariant phase space
$d R_4(p_{\gamma p}; p'_N, p'_\pi, k_\ell, k_{\bar{\ell}})$
and the kinematical range of the reaction (\ref{Sullivan_process}) are specified in Appendix~\ref{App_A}.
\begin{widetext}
The corresponding 8-fold differential cross section is expressed as
\be
d ^8\sigma_{\gamma p \to n \pi^+ \ell \bar{\ell} }(W^2)=\frac{1}{2(2 \pi)^8  {\lambda^{1/2}\left(W^2, m_N^2, 0\right)}}   \overline{\left|\mathcal{M}_{\gamma p \to n \pi^+ \ell \bar{\ell}}\right|^2}    d R_4(p_{\gamma p}; p'_N, p'_\pi, k_\ell, k_{\bar{\ell}}),
\label{eq:8_FullXS}
\ee
where $\overline{\left|\mathcal{M}_{\gamma p \to n \pi^+ \ell \bar{\ell}}\right|^2}$ stands for the squared amplitude summed over the polarizations of the final-state leptons and neutron and
 averaged over the polarizations of the initial state photon and of the proton target.
\end{widetext}

Within the Sullivan 
approximation, the amplitude of 
(\ref{Sullivan_process}) is presented as a product 
of $p \to n \pi^+$ and $\gamma \pi^+ \to \pi^+ \ell \bar{\ell}$ subprocesses.
Therefore,
\be
&&
\overline{\left|\mathcal{M}_{\gamma p \to n \pi^+ \ell \bar{\ell}}\right|^2}=
\overline{|{\cal M}_{p \to \pi^+ n}|^2} \frac{1}{(t-m_\pi^2)^2}  \overline{|\mathcal{M}_{\gamma \pi^+ \to \pi^+ \ell \bar{\ell}} |^2}.
\nn \\ &&
\ee

For spin-averaging squaring the amplitude of the 
$p
\to n
\pi^+
$ subprocess we get:
\be
&&
\overline{|{\cal M}_{p \to \pi^+ n}|^2}
\nn \\ && = -\frac{g_{\pi N N}^2}{2} F^2(t) (
\sqrt{2}
)^2
{\rm Tr} \left\{ (\hat{p}'_N+m_N) \gamma_5 (\hat{p}_N+m_N) \gamma_5\right\}
\nn \\ && =-2 g_{\pi NN}^2 t F^2(t).
\label{Mpin_squared}
\ee
Here $g_{\pi N N}=13.05$ is the pion-nucleon coupling; $\sqrt{2}$ is the Clebsh-Gordan coefficient for the $\pi^+ p n$ effective vertex; and the phenomenological form factor $F(t)$,
intended to  soften the pion-nucleon vertex when the pion virtuality $t$ becomes large compared to
$m_\pi^2$,
is specified in Ref.~\cite{Amrath:2008vx}:
\be
F(t)= \frac{\Lambda^2-m_\pi^2}{\Lambda^2-t},
\ee
with $\Lambda=0.8$~GeV, as suggested in Ref.~\cite{Koepf:1995yh}.

In the generalized Bjorken limit, apart from the TCS contribution, $\overline{|\mathcal{M}_{\gamma \pi^+ \to \pi^+ \ell \bar{\ell}} |^2}$ 
includes contribution from the Bethe-Heitler (BH) scattering process depicted in  Fig.~\ref{fig:BH}, as well as the interference between the two BH and TCS amplitudes.

\section{Scattering amplitudes and their contributions to the cross-sections}
\label{Sec_3}
In this Section we specify the contribution of the Bethe-Heitler
process and of the TCS into the cross section of the reaction (\ref{Sullivan_process}).

\subsection{Bethe-Heitler contribution} 
\label{Sec_BH}

\begin{figure}[t]
\begin{center}
\includegraphics[height=0.25\textwidth]{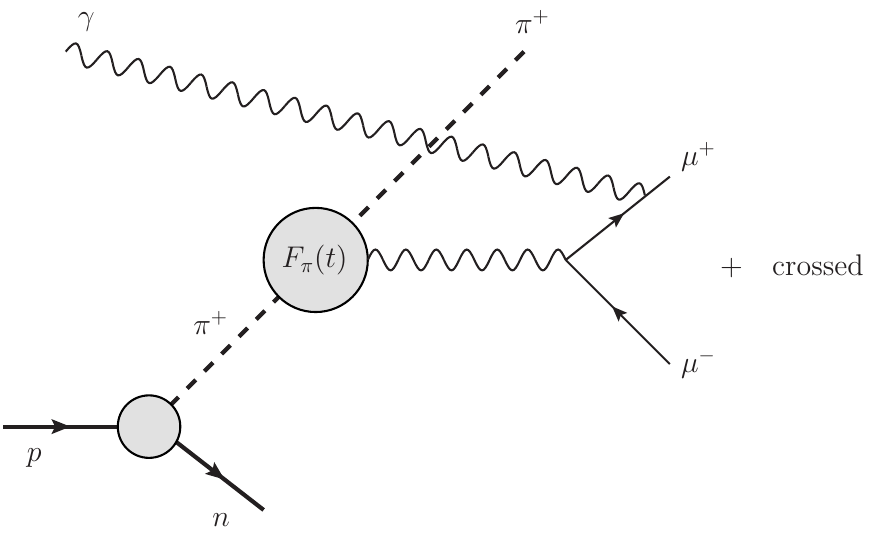}
\end{center}
                \caption{ Bethe Heitler contribution for   the Sullivan process $\gamma p \to \gamma \pi^+ n \to \ell^+ \ell^- \pi^+ n$. $F_\pi(t)$ stands for the electromagnetic pion form factor.}
\label{fig:BH}
\end{figure}

In this subsection we address the Bethe-Heitler (BH) subprocess off a quasi-real pion ($p_\pi^2=t$), where the incoming photon couples to one of the produced leptons (see Fig.~\ref{fig:BH}). 
\be
&&
\pi(p_\pi)+ \gamma(q) 
\to \pi(p_\pi') +\ell(k_\ell)+ \bar{\ell}(k_{\bar{\ell}}).   
\label{BH_subprocess}
\ee
We make use of the notations for the BH lepton momenta and total pion momentum%
\footnote{$P_\pi$ has to be distinguished from the average pion momentum $\bar{P}_\pi= \frac{1}{2} (p_\pi+p'_\pi)$.}:
\begin{eqnarray}
& L_1&=k_\ell-q; \ \ L_2=q-k_{\bar{\ell}}; \nn \\ & P_\pi&=p_\pi+p'_\pi. 
\label{Def_momenta_BH}
\end{eqnarray}

The amplitude, corresponding to this
subprocess (\ref{BH_subprocess}), 
reads 
\be 
&&
 \mathcal{M}_{\gamma \pi^+ \to \pi^+ \ell \bar{\ell} \;BH} \nn \\ && = e^3 \frac{F_\pi(t_\pi)}{t_\pi}  \varepsilon_\mu(q,\lambda_\gamma) (P_{\pi })_\nu\bar u (k_\ell) \Gamma^{\mu \nu} v(k_{\bar{\ell}}).
 \label{eq:BH_1}
\ee
where $\bar{u} (k_\ell)$ and $v(k_{\bar{\ell}})$ stand for the Dirac spinors of the produced lepton and antilepton and
\be
\Gamma^{\mu \nu}=\left[\frac{\gamma^\mu 
(\hat{L}_1+m_\ell)
 \gamma^\nu
 }{
 L_1^2-m_\ell^2}+\frac{ 
 \gamma^\nu
 (\hat{L}_2+m_\ell)
 \gamma^\mu
 }{
 L_2^2-m_\ell^2} \right].
\ee
\\

The squares of momenta in the denominators of lepton propagators in (\ref{eq:BH_1}) are expressed as
\be
&&
L_1^2=(k_\ell-q)^2= \frac{(2m_\ell^2-Q'^2+t_\pi)+b}{2};
\nn \\ &&
L_2^2=(q-k_{\bar{\ell}})^2= \frac{(2m_\ell^2-Q'^2+t_\pi)-b}{2},
%
\label{Expr_D12}
\ee
where $b$ is specified in Eq.~(\ref{Def_b}).

To square and spin average the BH amplitude we use 
$\frac{1}{2} \sum_\lambda \varepsilon_\nu{(q,\lambda)} \varepsilon_\sigma^* {(q,\lambda) }=-\frac{1}{2} g_{\nu \sigma}$
to sum-average over polarizations of the initial photon.

Then, accounting for the contribution of the two diagrams,
\begin{widetext}
\be
\overline{|\mathcal{M}|}_{
\rm BH}^2 = - \frac{1}{2} \left(e^3 \frac{F_\pi(t_\pi)}{t_\pi}   \right)^2 \left( \frac{T_{11}}{\left(L_1^2 -m_\ell^2   \right)^2} + \frac{T_{22}}{\left( L_2^2 -m_\ell^2 \right)^2}+ \frac{2 T_{12}}{(L_1^2-m_\ell^2 )( L_2^2-m_\ell^2 )}   \right),
 \label{A_BH_squared}
\ee
\end{widetext}
where the explicit expression for traces $T_{11}$,
$T_{22}$ and $T_{12}$ are specified in Eqs. (\ref{Def_T11})-(\ref{Def_T12}).

Let us stress that Eq.~(\ref{A_BH_squared}) is completely general: it is valid both in the near-forward ($t_\pi \sim t_\pi^+$, , $u_\pi \sim u_\pi^-$) and near-backward
($t_\pi \sim t_\pi^-$, $u_\pi \sim u_\pi^+$) kinematical regimes. 


\subsection{TCS and the interference term}

To specify the TCS amplitude we define the pion Compton tensor
\be
&&
T_\pi^{\alpha \beta}\left(p_\pi, p^{\prime}_\pi, q, q^{\prime}\right)
\nn \\ && =i \int d^4 z e^{-i q \cdot z}\left\langle\pi\left(p^{\prime}_\pi\right)\right| T\left\{J_{\mathrm{em}}^\alpha(z) J_{\mathrm{em}}^\beta(0)\right\}|\pi(p_\pi)\rangle,
\nn \\ &&
\ee
where indices $\alpha$ and $\beta$ refer, respectively, to the incoming real photon and outgoing virtual photon.

To the leading twist-2 accuracy, 
\be
T_\pi^{\alpha \beta}=-g_T^{\alpha \beta} \mathcal{H}_\pi\left(\eta, t_\pi; Q^{\prime 2}\right)+\text { power corrections },
\ee
where  
${\mathcal H}_\pi\left(\eta, t_\pi; Q^{\prime 2}\right) \equiv {\mathcal H}_\pi$ 
is the pion time like Compton form factor and
$g_T^{\alpha \beta}$ is the gauge-invariant transverse projector
\be
g_T^{\alpha \beta}=g^{\alpha \beta}-\frac{q^\alpha q^{\prime \beta}+q^{\prime \alpha} q^\beta}{q \cdot q^{\prime}}+\frac{Q^{\prime 2} q^\alpha q^\beta}{\left(q \cdot q^{\prime}\right)^2},
\ee
that  satisfies 
\be
q_\alpha g_T^{\alpha \beta}=0, \quad q_\beta^{\prime} g_T^{\alpha \beta}=0.
\ee

\begin{figure}[!htp]
    \centering
    \includegraphics[width=0.99\linewidth]{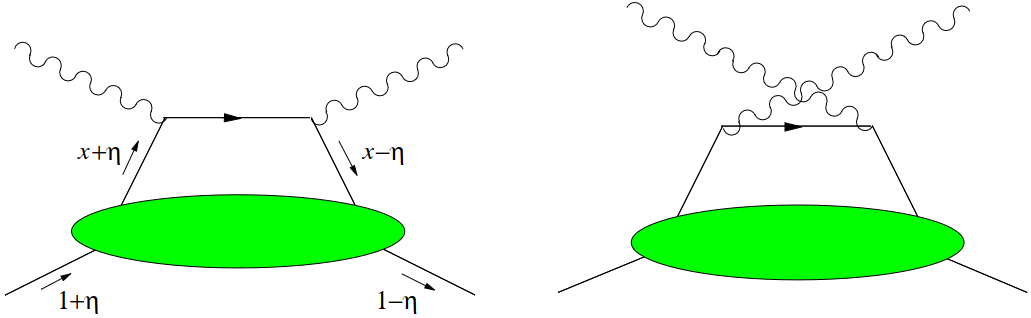}
    \caption{The time like Compton scattering amplitude at leading-twist and leading-order.}
    \label{fig:TCS_LTLO}
\end{figure}

To the LO accuracy, the quark contribution into ${\mathcal H}_\pi$ from the handbag diagrams depicted in Fig.~\ref{fig:TCS_LTLO} reads
\be
&&
{\mathcal H}_\pi=\int_{-1}^1 d x 
\sum_q^{n_F} 
e_q^2\left(\frac{1}{x-\eta-i \varepsilon}+\frac{1}{x+\eta+i \varepsilon}\right) \nn \\ &&
\times 
H^q(x, \eta, t_\pi; Q'^2) 
,
\ee
where
\be
\eta=-\frac{\left(q-q^{\prime}\right) \cdot\left(q+q^{\prime}\right)}{\left(p_\pi+p^{\prime}_\pi\right) \cdot\left(q+q^{\prime}\right)} \simeq \frac{\tau_\pi}{2-\tau_\pi}
\ee
is the TCS skewness variable. 

Then
\be
\mathcal{M}_{\mathrm{\gamma \pi^+ \to \pi^+ \ell \bar{\ell} \; TCS}}=\frac{e^3}{Q'^2} \varepsilon_\alpha(q) T_\pi^{\alpha \beta} \bar{u}(k_\ell) \gamma_\beta v\left(k_{\bar{\ell}}\right). 
\label{TCS_amplitude}
\ee

Squaring and spin averaging (\ref{TCS_amplitude}) gives
\be
&&
\overline{\left|\mathcal{M}\right|}_{
\mathrm{
TCS}}^2
=
\frac{2 e^6}{Q^{\prime 2}}\left|\mathcal{H}_\pi\right|^2\left(1+\frac{2 g_T\left(k_{\ell}, k_{\ell}\right)}{Q^{\prime 2}}\right),  
\label{M2TCS_explicit}
\ee
where
\be
g_T\left(k_{\ell}, k_{\ell} \right ) \equiv g_T^{\alpha \beta} k_{{\ell} \, \alpha} k_{{\ell} \, \beta}=
m_{\ell}^2-\frac{Q^{\prime 2} L}{\left(Q^{\prime 2}-t_\pi\right)^2},
\ee
with 
\be
L \equiv (L^2_1-m_\ell^2)(L^2_2-m_\ell^2)= \frac{1}{4}\left[\left(Q'^{2}-t_\pi\right)^2-b^2\right]. 
\ee

The interference between the Bethe-Heitler off a pion and near-froward TCS off a pion is given by
\be
&&
|\mathcal{M}|_{
\mathrm{INT} }^2 \nn \\ && =2 \operatorname{Re}\left[\mathcal{M}_{
\gamma \pi^+ \to \pi^+ \ell \bar{\ell} \;
\mathrm{BH}} \mathcal{M}_{\gamma \pi^+ \to \pi^+ \ell \bar{\ell} \; \mathrm{TCS}}^*\right] .
\ee
Summing and averaging over the initial photon polarizations,
we get
\be
&&
\overline{|\mathcal{M}|}_{\mathrm{
INT  }}^2 \nn \\ && =\frac{e^6 F_\pi(t_\pi)}{t_\pi Q^{\prime 2}} \operatorname{Re}\left[\mathcal{H}_\pi^*   g_{T \nu}{ }^\beta\left(\ L_{1 \; {\rm INT}}^{\nu  }{ }_\beta + L_{2 \; {\rm INT }}^\nu  { }_\beta \right)\right]. \nn \\ &&
\label{Conv_Interference}
\ee
where the interference tensors for the contributions of the two diagrams
listed in (\ref{eq:BH_1}) read
\be
&&
 L_{1 \; {\rm INT}}^{\nu  }{ }_\beta
 \nn \\ && = \frac{1}{L_1^2-m_\ell^2}\operatorname{Tr}\left[ 
(\hat{k}_\ell+m_\ell) \gamma^\nu   (\hat{L}_1 +m_\ell) \hat{P}_\pi   (\hat{k}_{\bar{\ell}} -m_\ell) \gamma_\beta
\right], \nn \\ &&
 L_{2 \; {\rm INT}}^{\nu}{ }_\beta \nn \\ && =\frac{1}{L_2^2-m_\ell^2}\operatorname{Tr}\left[ 
(\hat{k}_\ell+m_\ell) \hat{P}_\pi   (\hat{L}_2 +m_\ell)\gamma^\nu   (\hat{k}_{\bar{\ell}}-m_\ell) \gamma_\beta
\right]. \nn \\ &&
\ee
The scalar invariants occurring in the convolution (\ref{Conv_Interference}) can be expressed through those listed in (\ref{Useful_inv}). This yields
\be
\begin{aligned}
& \overline{|\mathcal{M}|}_{\mathrm{
INT  }}^2= \frac{8 e^6 F_\pi\left(t_\pi\right) \operatorname{Re} \mathcal{H}_\pi}{t_\pi Q^{\prime 2}} \\
& \times\Bigg[\left(1+\frac{Q^{\prime 2}\left(q \cdot q^{\prime}\right)}{L}\right) g_T\left(k_{\ell}, P_\pi\right) \\
& \quad+\frac{2\left(q \cdot q^{\prime}\right)\left(a+\frac{b}{2}\right)-b\left(P_\pi \cdot q\right)}{L} g_T\left(k_{\ell}, k_{\ell}\right) \Bigg],
\end{aligned}
\label{M2INT_explicit}
\ee
where 
$a$ 
is defined in 
(\ref{Def_a}) 
and 
\be
\begin{aligned}
g_T\left(k_{\ell}, P_\pi\right)= & \frac{1}{2}\left(a+\frac{b}{2}\right)+\frac{b\left(P_\pi \cdot q^{\prime}\right)}{2\left(Q^{\prime 2}-t_\pi\right)} \\
& -\frac{b Q^{\prime 2}\left(P_\pi \cdot q\right)}{\left(Q^{\prime 2}-t_\pi\right)^2}.
\end{aligned}
\ee


%


\subsection{The quasi-real extension}
High-energy photon beams are secondary beams produced from a high-energy electron beam. Consequently, there are more electron-beam than photon-beam experiments collecting data on protons that could be of interest
for Sullivan TCS. Indeed, an electron beam impinging on a hadron target acts as a source of quasi-real photons, some of them probing a virtual pion emitted by a nucleon. Following the methodology introduced in~\cite{PhysRevD.107.094035}
to go from TCS to double DVCS, the quasi-real Sullivan TCS cross section is obtained by multiplying 
Eq.~(\ref{eq:8_FullXS}) with the following equivalent photon flux:
\begin{equation}
\frac{d \sigma_{e\to e \gamma^*}}{dy\; dQ^2\; d\Psi_e}
  = \frac{\alpha_{_{em}}}{4\pi^2Q^2}
    \times\left(1+\frac{\left(1-y\right)^2}{y}-\frac{2\;y\;m^2_e}{Q^2}\right)\;,
\end{equation}
where $y=\frac{p\cdot q}{p\cdot k}$ is the so-called inelasticity variable,
$Q^2=-q^2=-(k-k')^2$ is the spacelike photon virtuality, and $\Psi_e$ is the azimuthal angle of the scattered electron. 

The following substitutions must also be carried out in Eqs.~(\ref{eq:1Lambda}), (\ref{Range_t}), 
(\ref{eq:2lambda})
--(\ref{u_pi_threshold}), (\ref{eq:qvirt}) and (\ref{eq:pvirt}) to take into account the low but non-zero virtuality of the incoming photon:
\begin{eqnarray}
\lambda^{1/2}(W^2,m_N^2,0) \qquad &\to& \qquad \lambda^{1/2}(W^2,m_N^2,-Q^2) \nn \\
\lambda^{1/2}(s_\pi,t,0) \qquad &\to& \qquad \lambda^{1/2}(s_\pi,t,-Q^2)\nn\\
s_\pi+t \qquad &\to& \qquad s_\pi+t+Q^2 \nn \\
s_\pi-t \qquad &\to& \qquad s_\pi-t-Q^2\;. \nn
\end{eqnarray}

Electron-beam experiments reach much higher luminosities than photon-beam experiments, which compensates for the
significant reduction of the cross section caused by the virtual photon flux.

\section{Statistics and observables at various facilities}
\label{Statistics and observables}
After a brief description of two pion GPD models including both quark and gluon contributions, final state geometries, statistics and observables are computed via Monte-Carlo simulation. The study is extended to quasi-real incoming photons to cover electron-beam facilities such as the future electron-ion collider. 

\subsection{Pion GPD models}
\label{ssec:GPD}
Timelike Compton Scattering is the time-reversal process of deeply virtual Compton scattering. To illustrate the complementarity of both processes, the same pion GPD models used for Sullivan DVCS in~\cite{Chavez:2021llq} have been implemented for this study. A first model is based on pion PDF derived with Continuum Schwinger methods (CSM) matching the large-x$_B$ behaviour observed in experimental data and confirmed by lattice QCD computations. To respect the fundamental properties of a GPD, the authors of ~\cite{Chavez:2021llq,Chavez:2022tkf} have applied the lightfront wavefunction formalism to build the DGLAP region of the GPD from the PDF and used the GPD covariant extension to compute the ERBL region. This approach provides a quark GPD model at the low scale of 331~MeV which must be evolved to experimental scales. The gluon GPD results from the evolution of the quark GPD. A grid of DVCS Compton Form Factors has then been computed at Next-to-leading order, spanning $Q^2$ from 1 to 10~GeV$^2$, $\xi$ from 10$^{-4}$ to 1 and $|t_{\pi}|$ up to 0.6~GeV$^2$ to compute statistics and observables in ~\cite{Chavez:2021llq}. A second phenomenological GPD model, which we call the ADL model~\cite{Amrath:2008vx}  is built from the Gluck-Reya-Schienbein (GRS) pion PDFs~\cite{Gl_ck_1999} convoluted with a Radyushkin's double distribution Ansatz~\cite{PhysRevD.61.074027}. Its $t_\pi$-dependence is modeled through a Regge-like parametrization fitted to the pion's electromagnetic and gravitational form factor data~\cite{Diehl_2005}. Finally a \emph{no gluon} alternative version of both models is obtained by setting the gluon contribution to 0.

Based on analytical continuation~\cite{Mueller_2012,Moutarde:2013}, Eq.~(\ref{eq:Dispersive}) relates timelike and spacelike Compton Form Factors. Whereas the leading-order (LO) continuation leads to the timelike CFF being the complex conjuguate of the spacelike CFF, the next-to-leading order relation needs a partial derivative in $Q^2$ numerically assessed in this work.    
\begin{equation}
    \mathcal{H}^{^{TCS}}=\mathcal{H}^{*}-i\pi Q^2 \frac{\partial \mathcal{H}^*}{\partial Q^2}\;,
    \label{eq:Dispersive}
\end{equation}

\begin{widetext}
\begin{figure*}
\includegraphics[width=0.5\linewidth]{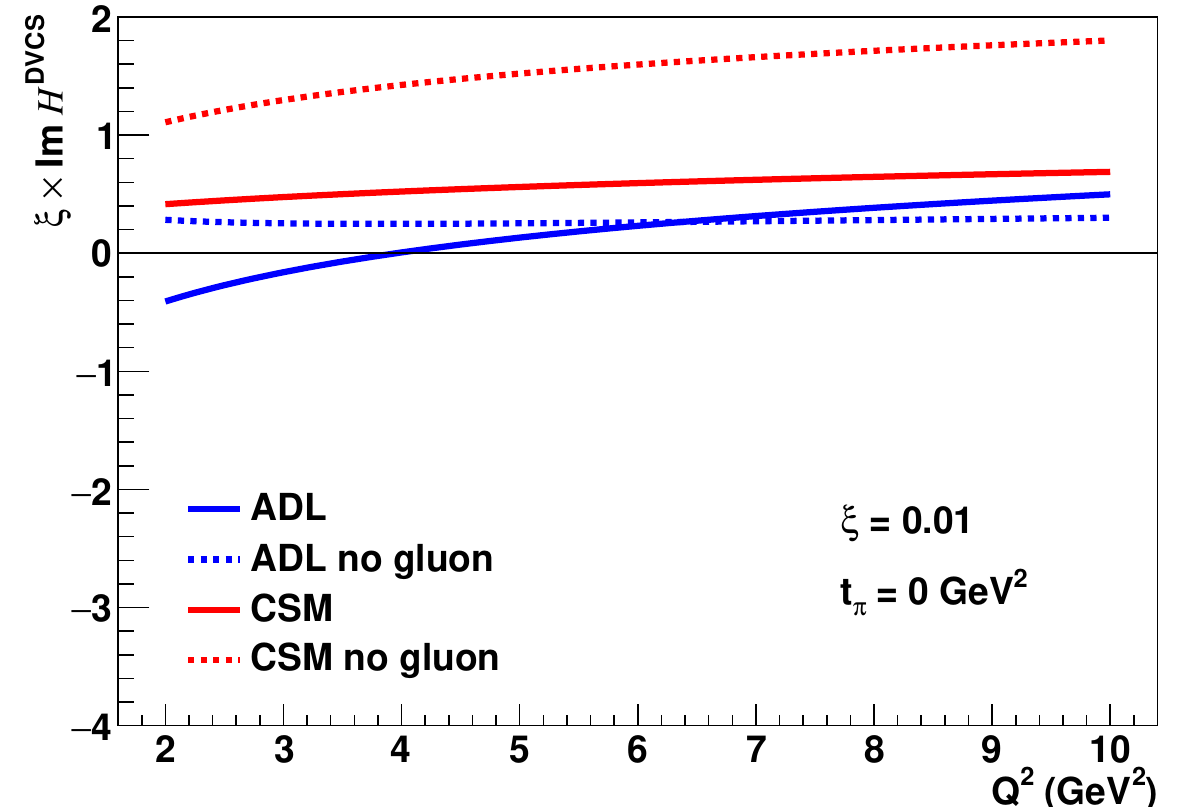}\includegraphics[width=0.5\linewidth]{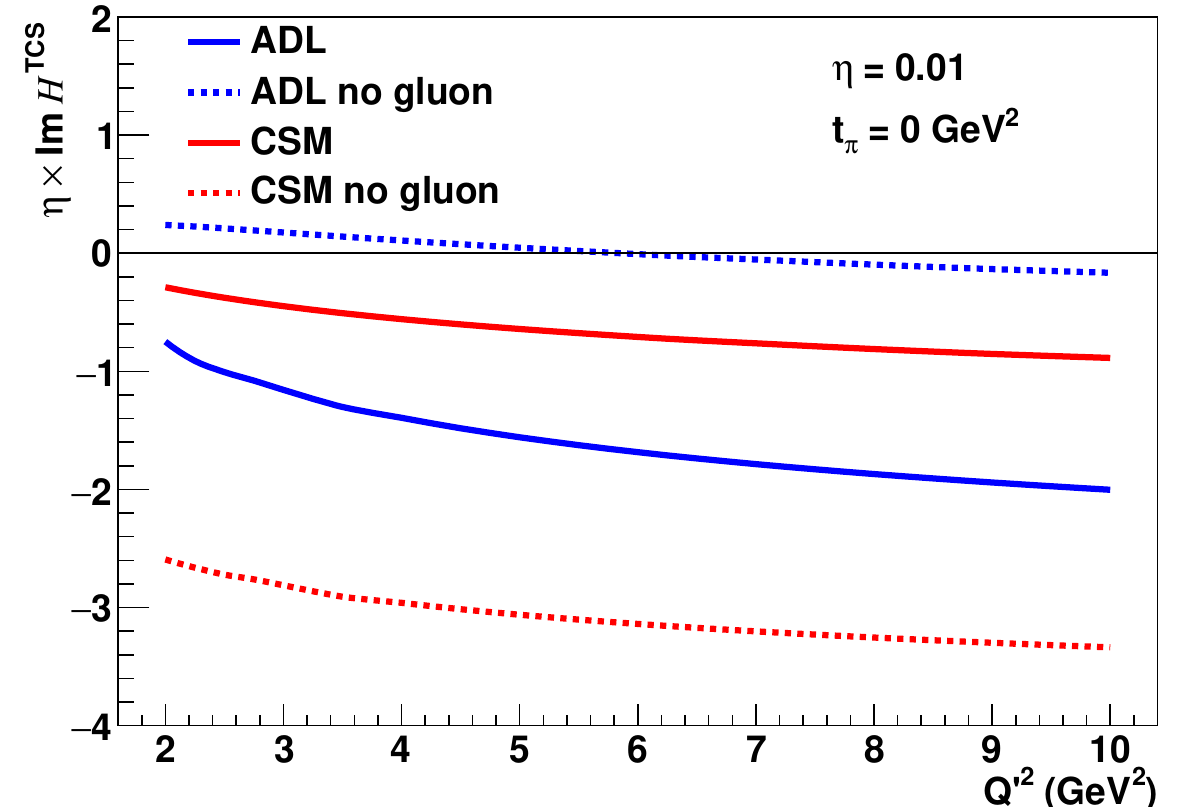}\\
\includegraphics[width=0.5\linewidth]{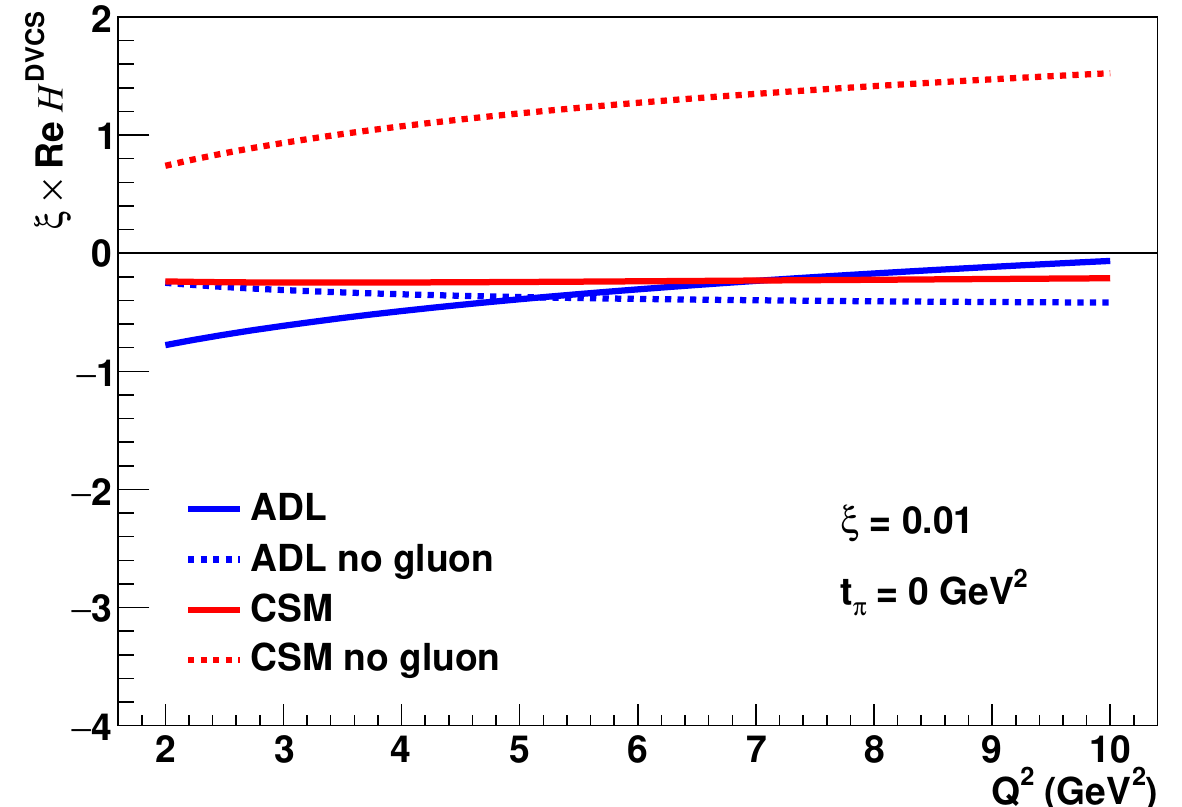}\includegraphics[width=0.5\linewidth]{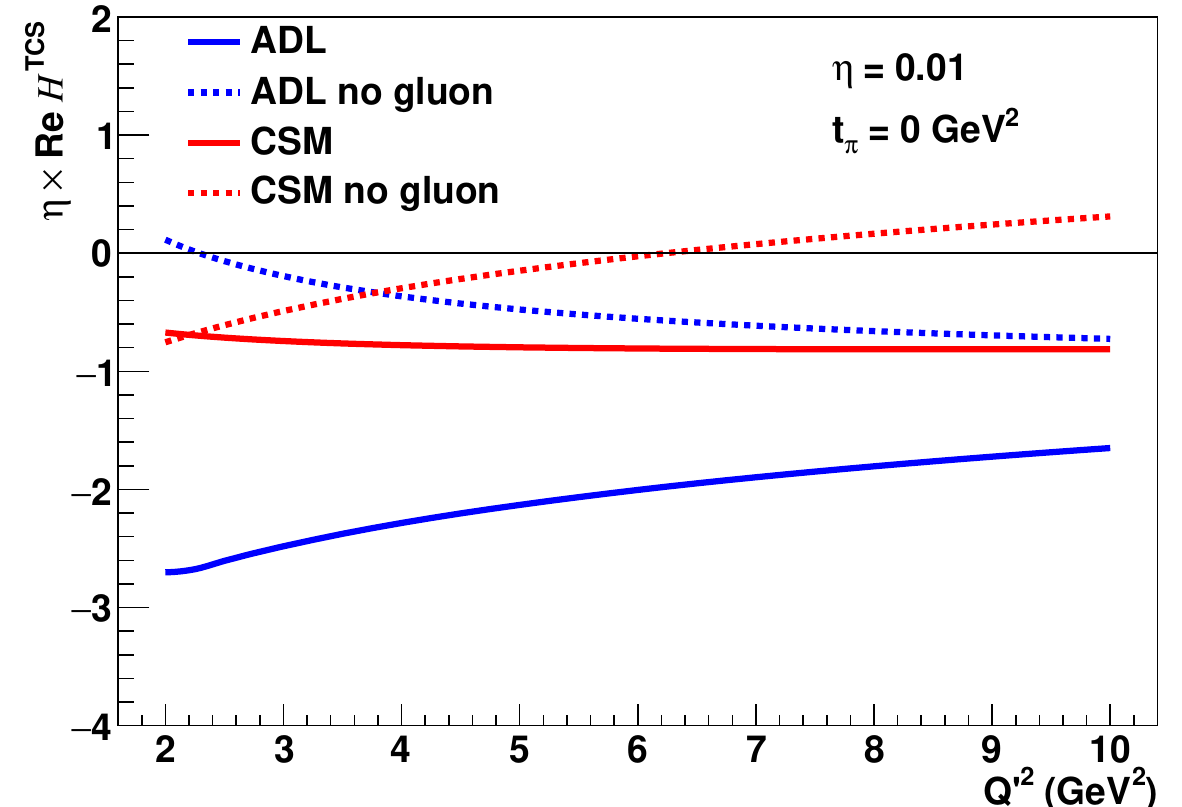}
\caption{\label{fig:DispCFF} Left column displays $\xi \times Re\mathcal{H}^{^{DVCS}}$ and $\xi \times Im\mathcal{H}^{^{DVCS}}$ for $\xi$=10$^{-2}$ as function of $Q^2$ for $t_{_{\pi}}=0$ GeV$^2$. Right column shows $\eta \times Re\mathcal{H}^{^{TCS}}$ and $\eta \times Im\mathcal{H}^{^{TCS}}$ for  $\eta$=10$^{-2}$ as function of $Q'^2$ for $t_{_{\pi}}=0$ GeV$^2$ using the analytic  relation between the timelike and spacelike quantities.}
\end{figure*}
\end{widetext}

Figure~\ref{fig:DispCFF} compares both imaginary and real parts of spacelike and timelike Compton Form Factors (CFF) as function of the photon virtuality for $\xi$ and $\eta=0.1$. Considering first the spacelike CFFs, both models exhibit non-trivial differences: whereas the \emph{no-gluon} ADL model has a much softer $Q^2$-dependence than its full version, the contrary is observed for the CSM model. In order to understand how Eq.~(\ref{eq:Dispersive}) transforms spacelike CFFs into timelike CFFs, it is best to consider the full CSM model displaying the softest $Q^2$-dependence at small $Q^2$ and thus minimizing the term with the $Q^2$-derivative: the timelike CSM CFF is almost the complex conjuguate of the spacelike CSM model for virtuality of 2~GeV$^2$. As $Q^2$ increases, the $Q^2$-dependence of all models flattens out but it may not be sufficient to cancel the $Q^2$-factor accompanying the $Q^2$-derivative and consequently to recover the LO analytical continuation at 10 GeV$^2$.  

\subsection{Monte-Carlo integration} 
When extended to quasi-real incoming photon, the Sullivan TCS cross-section depends on 11 interdependent kinematical variables and angles. In order to estimate the statistics and observables at various facilities, the integration is performed by Monte-Carlo methods, while also generating the 4-momenta of the particles for Geant4 simulation studies. Acting as the hard scale of the process, the virtuality of the timelike photon is generated above $Q'^2_{\min}=2$~GeV$^2$ and up to $Q'^2_{\max}=10$~GeV$^2$ when allowed by $s_\pi$. The following formulas apply to the generation for an electron-induced process in the quasi-real limit. The real photon case is simply recovered by setting $Q^2$=0, $y=1$ and setting the virtual photon flux to 1. The virtuality of the pion remains above $t_{\max}=-0.6$~GeV$^2$ to apply the one-pion-exchange description. The value $t_{\max}$ sets a maximal value for $x_\pi$ being the fraction of the proton energy carried by the virtual pion in the $e/\gamma p$-center of mass, and given by: 
\be
x_\pi^{\max}=\tfrac12\left(\sqrt{\tau_0^2+4\tau_0}-\tau_0\right),\ \tau_0=-t_{\max}/M_n^2\;.
\ee \\
If an electron beam is used at the considered facility, the first generated particle is the virtual photon characterized by its virtuality $Q^2$, the inelasticity $y$ and $\Psi_e$ being its azimuthal angle around the electron beam. The inelasticity cannot be lower than $y_{\min}=\frac{(m_\pi+\sqrt{Q'^2_{\min}})^2}{s\,x_\pi^{\max}}$, otherwise the virtual pion-photon system lacks sufficient energy to produce a timelike photon at $Q'^2_{\min}$. To remain in the quasi-real limit, $Q^2_{\max}$ is set to $0.1\times Q'^2_{\max}=1$~GeV$^2$. As the squared transverse momentum of the scattered electron must be a positive quantity, the virtuality of the photon has a minimum depending on the inelasticity variable:
\be
Q^2_{\min}=\frac{y^2 m_e^2}{1-y}\;.
\ee \\
Next, the variables related to the virtual pion flux - namely $t$, $x_\pi$ and $\Psi_N$ (the azimuthal angle of the pion with respect to the proton beam)- are generated. Similarly to the virtual photon, a minimal value of $x_\pi$ is defined such that $s_\pi$ is sufficiently high to reach $Q'^2_{\min}$, and $t_{\min}$ such that the squared transverse momentum remains positive. Consequently, both variables are generated within:  
\begin{align}
x_\pi&\in\left[\frac{(\sqrt{Q'^2_{\min}}+m_\pi)^2+Q^2}{s\,y},\;x_\pi^{\max}\right],\\
t&\in\left[t_{\max},\;-\frac{x_\pi^2M_n^2}{1-x_\pi}\right].
\end{align}

At this stage, the initial state of the Sullivan process is fully determined, and so is the total energy $\sqrt{s_\pi}$ available for the current event. Consequently, the upper bound $Q_{\max}'^2$ for this event is given by $\left(\sqrt{s_\pi}-m_\pi\right)^2$. The squared momentum transfer to the pion $t_\pi$ is the last main kinematical variable to be drawn between $t_\pi^{\max}=-0.6$~GeV$^2$ and $t_\pi^{\min}(Q'^2,s_\pi)$.\\

Each variable is generated uniformly within a range whose boundaries may depend on previously generated variables. As a consequence, the density of events is not uniform across the entire phase space. To correct for this inhomogeneity, each event is weighted with a phase space factor $psf=\prod_i \Delta v_i$ where $v_i$ represents the length of the generation range. During the generation process of an event, a set of variables may prematurely close the phase space for subsequent variables. For instance, $t_\pi^{\min}$ is below -0.6~GeV$^2$ for large $Q'^2$ and relatively small $s_\pi$. When such situation occurs, the generation process is stopped while being still counted as a Monte-Carlo attempt. 

\subsection{Observables}
The TCS cross section represents between 1\% to, at most, approximately 10\% of the total cross section dominated by the Bethe-Heitler process. The information about the 3D structure of the proton is however accessible thanks to the interference term inducing an anisotropy in the decay of the timelike photon between the negatively and positively charged lepton subsequently referred as the charge asymmetry ($A_{C}$).

\begin{figure}[!h]
\includegraphics[width=\linewidth]{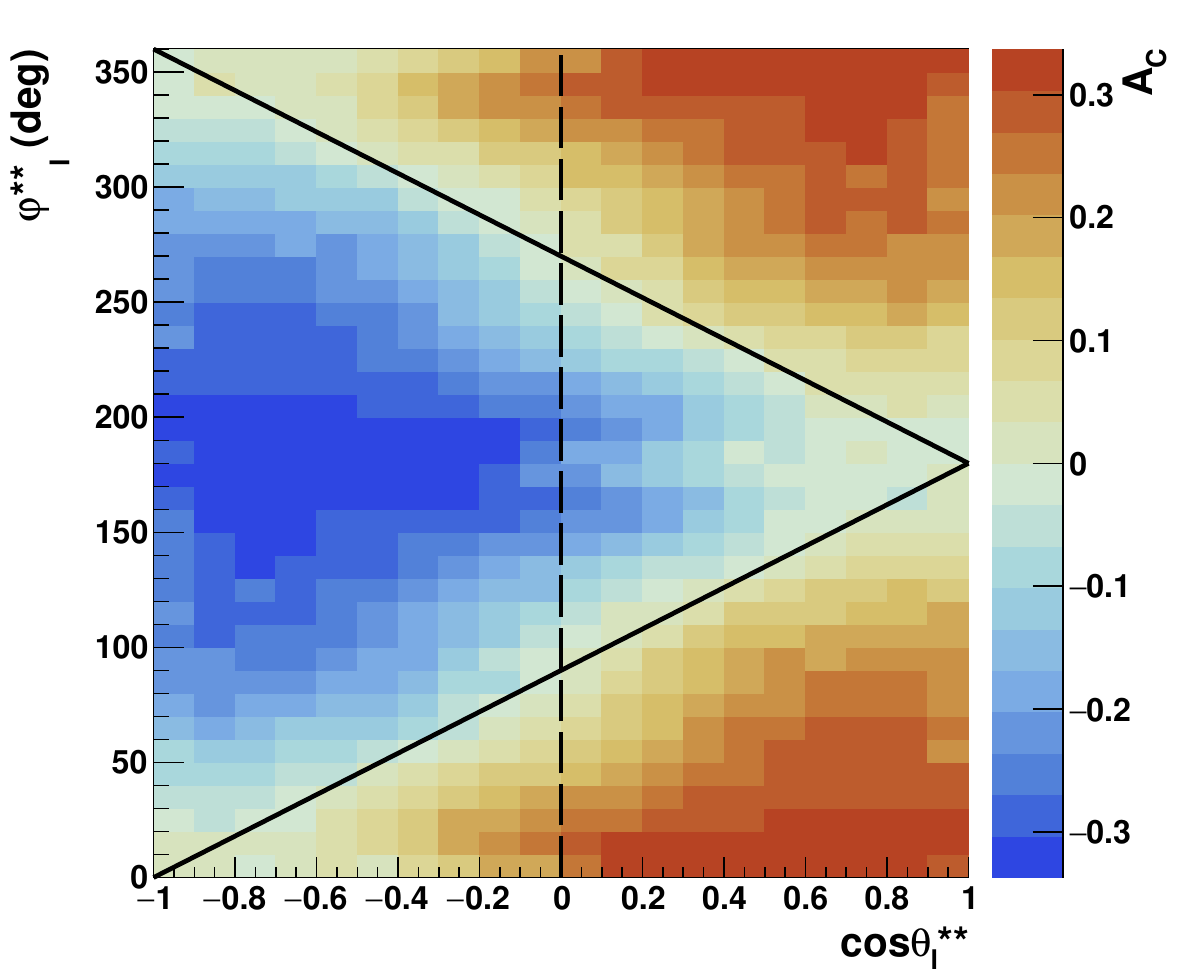}\\
\includegraphics[width=\linewidth]{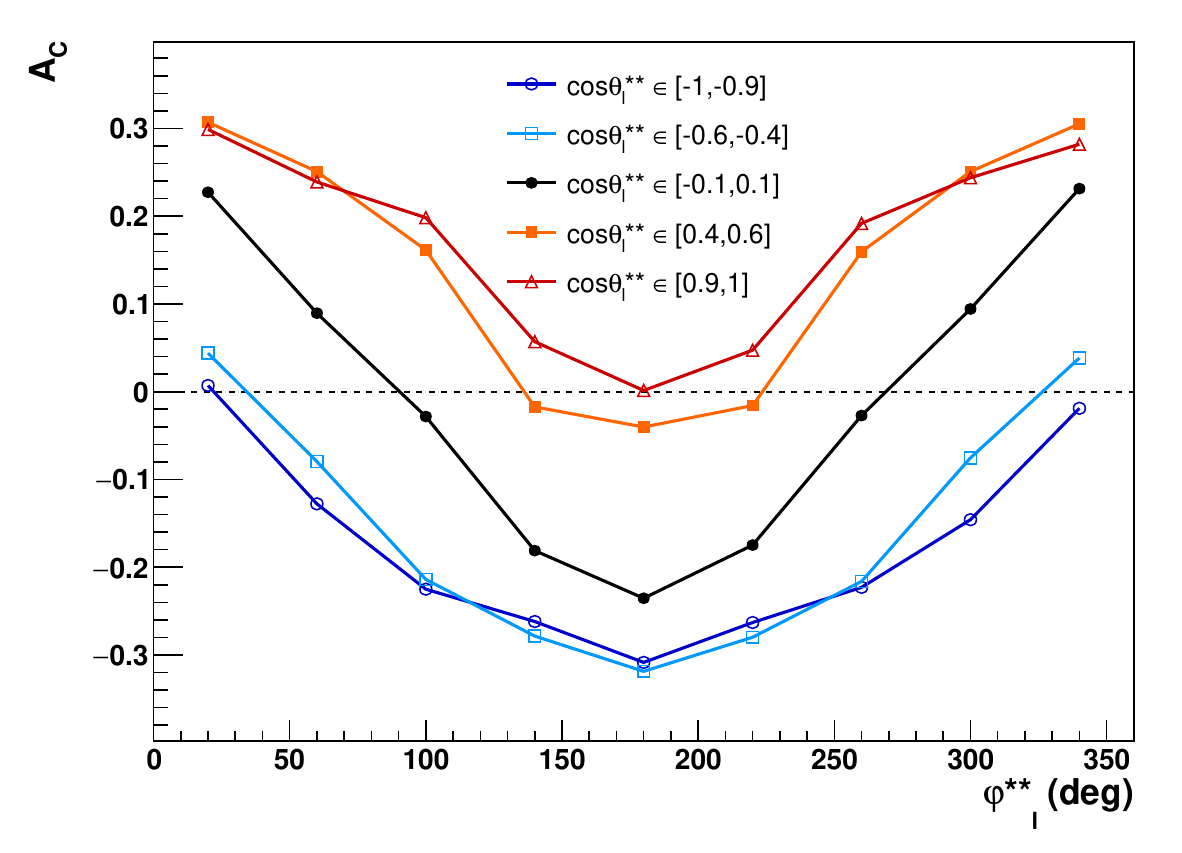}
\caption{\label{fig:AFB} Top: $A_{C}\left(\cos \theta^{**}_\ell, \varphi^{**}_\ell\right)$ introduced in Eq.~(\ref{eq:2D_AFB}) as a function of $\cos \theta^{**}_\ell$ and $\varphi^{**}_\ell$ for 
$E_\gamma$=8.5~GeV on a fixed proton target. The \textbf{P} region has negative asymmetry (blue) whereas the \textbf{E} region has positive asymmetry (red). Bottom: $A_{C}\left(\cos \theta^{**}_\ell, \varphi^{**}_\ell\right)$ for various $\cos \theta^{**}_\ell$-ranges. }
\end{figure}

Figure~\ref{fig:AFB} displays the asymmetry defined in Eq.~(\ref{eq:2D_AFB}): the cross section between two opposite directions of the electron are compared and normalized by their sum. 
\begin{equation}
A_C\left(\cos \theta^{**}_\ell, \varphi^{**}_\ell\right)=\frac{d\sigma (\theta^{**}_\ell,\varphi^{**}_\ell)-d\sigma(\pi-\theta^{**}_\ell,\pi+\varphi^{**}_\ell)}{d\sigma(\theta^{**}_\ell,\varphi^{**}_\ell)+d\sigma(\pi-\theta^{**}_\ell,\pi+\varphi^{**}_\ell)}\;.
\label{eq:2D_AFB}
\end{equation}

A positive asymmetry means that an electron is more often emitted along this direction than a positron, whereas a negative asymmetry indicates a direction favored for positrons.  
The explicit expression for $A_C$ in terms of the leading-twist amplitudes worked out in Sec.~\ref{Sec_3}:
\begin{equation}
A_C\left(\cos \theta^{**}_\ell, \varphi^{**}_\ell\right)=\frac{\overline{|\mathcal{M}|}
_{\mathrm{INT}}^2}{\overline{|\mathcal{M}|}_{\rm BH}^2+\overline{|\mathcal{M}|}_{\rm TCS}^2},
\label{eq:AFB}
\end{equation}
where 
$\overline{|\mathcal{M}|}_{\mathrm{INT}}^2$,
$\overline{|\mathcal{M}|}_{\rm BH}^2$
and 
$\overline{|\mathcal{M}|}_{\rm TCS}^2$
are specified, respectively, in 
Eqs.~(\ref{M2INT_explicit}), (\ref{A_BH_squared}) and (\ref{M2TCS_explicit}).

This anisotropy defines two clearly distinct regions in Fig.~\ref{fig:AFB}:
\begin{itemize}
\item A solid angle $\textbf{P}$, where the positron is preferentially emitted with $\varphi^{**}_\ell \in \left[\left(1+\cos\theta^{**}_\ell\right)\times \pi/2 , \left(3 - \cos \theta_\ell^{**}) \times\pi/2\right)\right]$. 
\item A solid angle $\textbf{E}$ being the complement of \textbf{P}, where an excess of electrons is produced. 
\end{itemize}

The corresponding key experimental observable $A^{exp}_{C}$ is therefore defined as:
\begin{equation}
A^{exp}_{C}=\frac{N_{\textbf{E}}-N_{\textbf{P}}}{N_\textbf{E}+N_\textbf{P}}\;,
\label{eq:AFB}
\end{equation}
with $N_\textbf{E}$ and $N_\textbf{P}$ being respectively the total number of events in which the electron is emitted into the solid-angle regions
\textbf{E} and \textbf{P}.
In \cite{CLAS:2021lky}, the charge asymmetry is referred to as the forward-backward asymmetry A$_{FB}$ since the electron is preferentially emitted forward collinear to the timelike photon momentum.

\subsection{Sullivan TCS at GlueX}
\begin{figure}[!h]
\includegraphics[width=\linewidth]{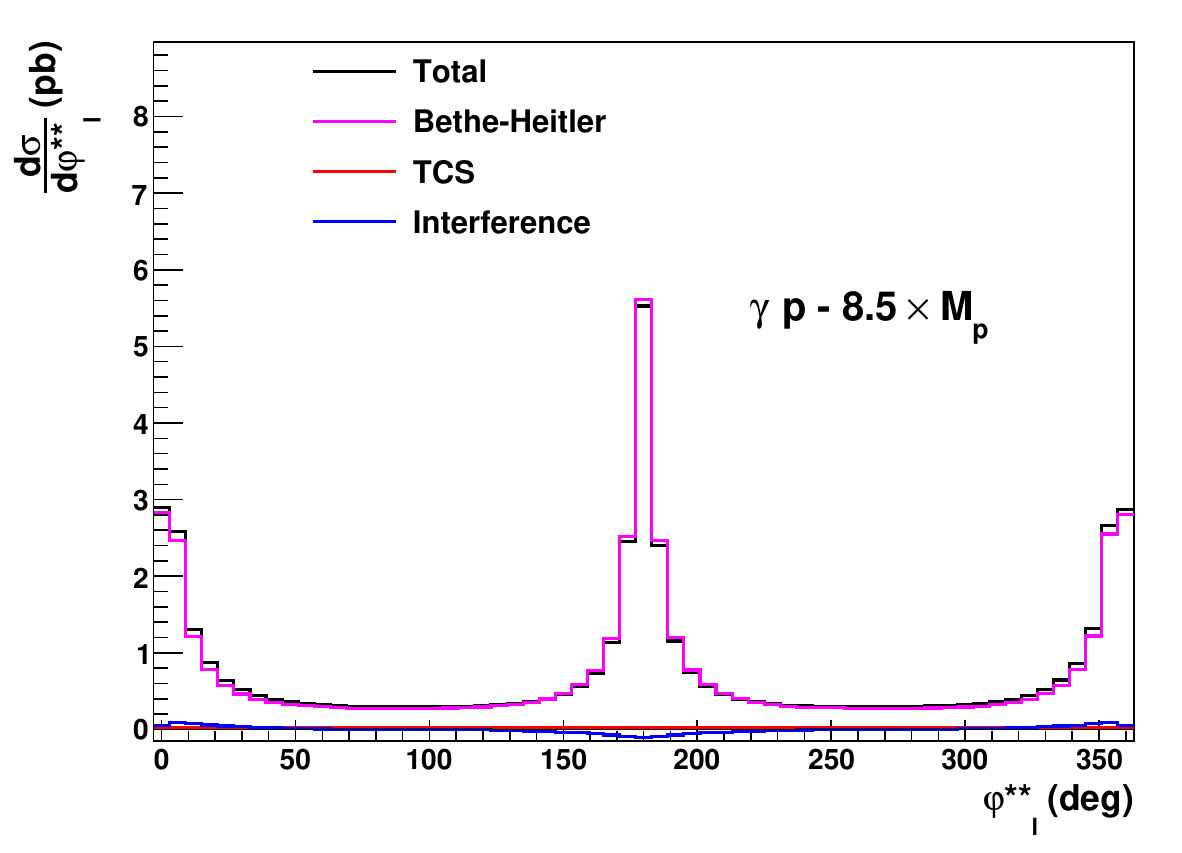}\\
\includegraphics[width=\linewidth]{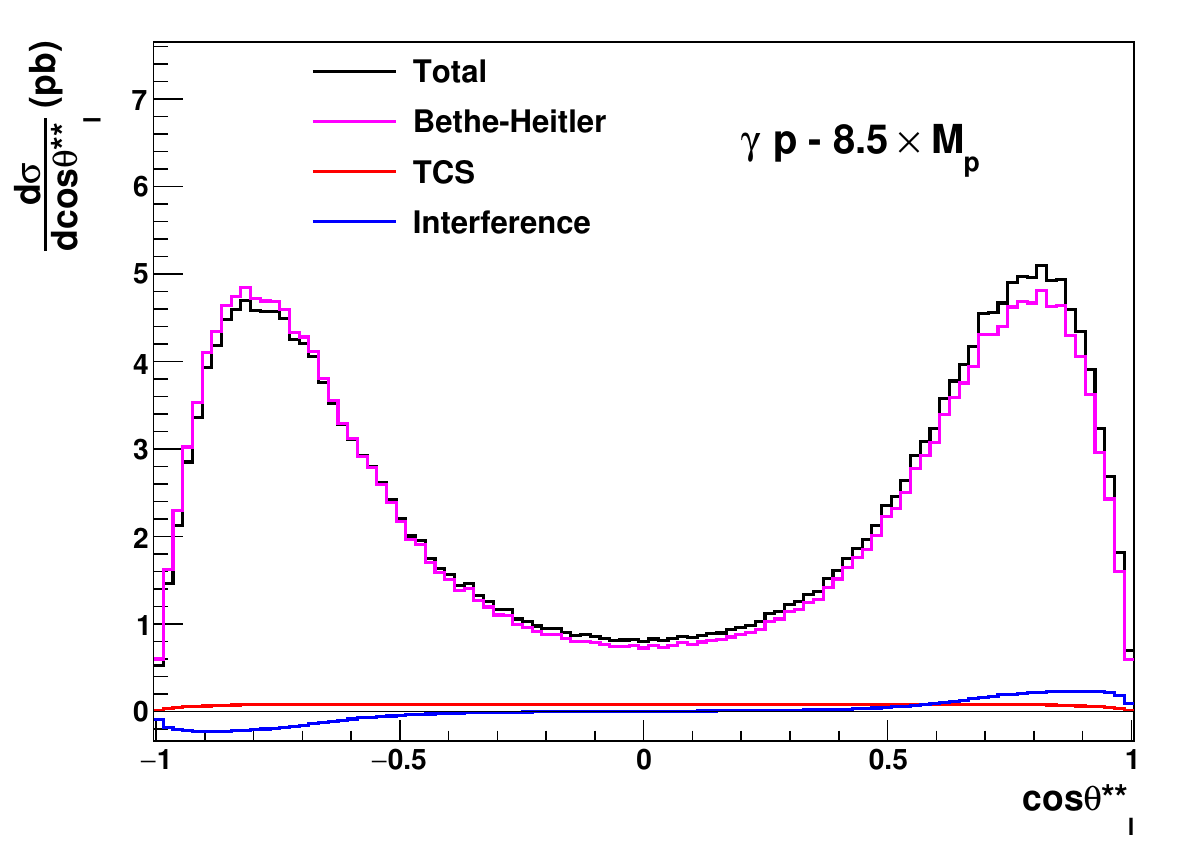}\\
\caption{\label{fig:GlueXCosPhi} Differential cross section in $\cos\theta^{**}_\ell$ (bottom) and $\varphi^{**}_\ell$ (top) for E$_\gamma$=8.5~GeV on a fixed proton target based on the CSM model. }
\end{figure}

The GlueX experiment running in Hall D of the Thomas Jefferson laboratory exploits a linearly polarized photon beam produced by coherent bremsstrahlung at E$_\gamma$=8.5~GeV. Between 2017 and 2026, the total luminosity of beam on a hydrogen target represents approximately 0.5 fb$^{-1}$. The next phase of data taking aims at collecting an additional 0.8 fb$^{-1}$ over the next years, therefore making GlueX worth being considered for TCS on a virtual pion. Figure~\ref{fig:GlueXCosPhi} displays the Bethe-Heitler, TCS and interference contributions differential in either $\cos \theta^{**}_\ell$ or $\varphi^{**}_\ell$ and integrated over all the other variables and angles. As previously mentioned, the process is dominated by the Bethe-Heitler with a TCS amplitude being at the percent level of the total cross section. After integration over $\cos \theta^{**}_\ell$ or $\varphi^{**}_\ell$, the interference contribution almost vanishes.

\begin{figure}[!h]
\includegraphics[width=\linewidth]{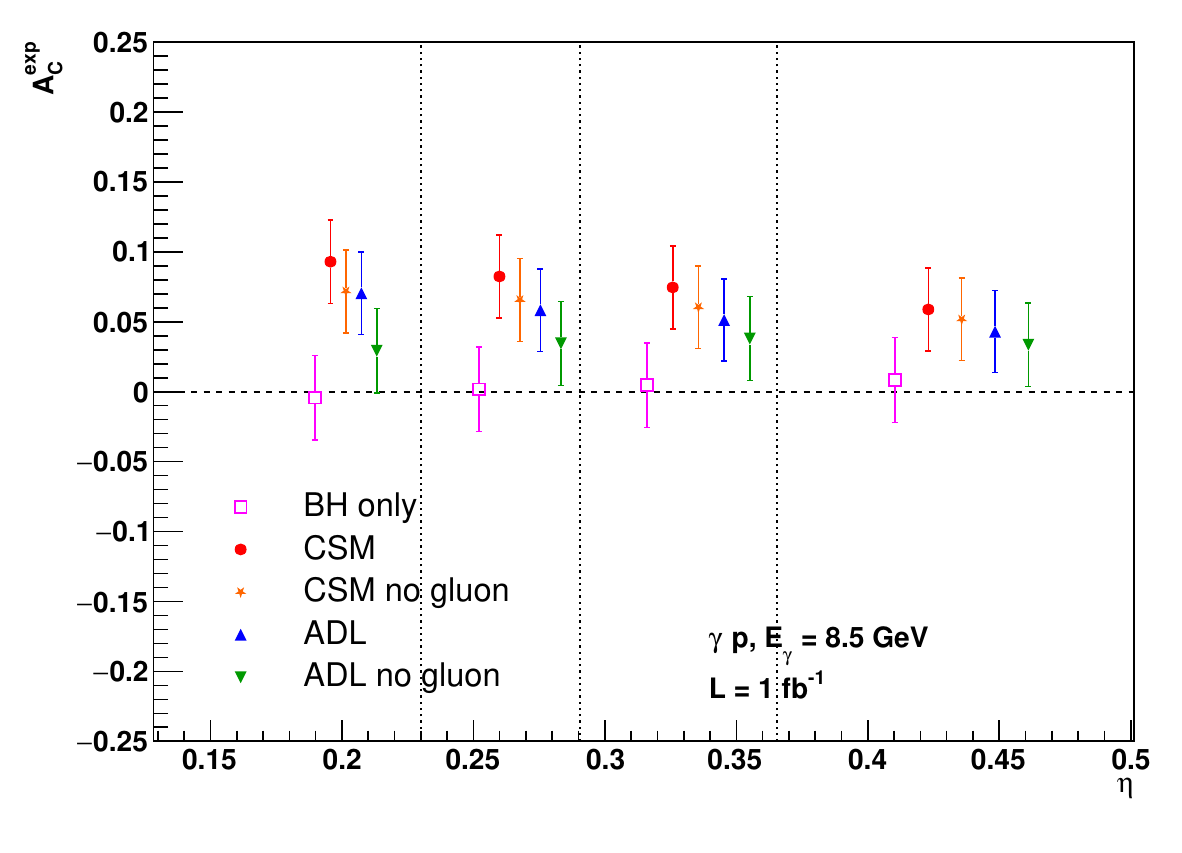}
\caption{\label{fig:GlueXAFB} Predictions of A$_{C}$ for GlueX as function of $\eta$ with statistical uncertainties equivalent to $\mathcal{L}=1$~fb$^{-1}$.}
\end{figure}

The charge asymmetry A$_{C}$ given by Eq.~(\ref{eq:AFB}) dramatically improves the sensitivity to the interference as shown in Fig.~\ref{fig:GlueXAFB}. The Bethe-Heitler process alone does not introduce any asymmetry and the Monte-Carlo integration code returns A$_{C}^{BH}$=0 as expected for all $\eta$-bins. Depending on the model, the charge asymmetry is expected between 0.05 and 0.1, with a 3$\sigma$-statistical significance for the smallest $\eta$-bin from 0. Although no geometrical acceptance was considered, the GlueX detector offers an excellent acceptance. As the $\eta$-bins are here determined with equivalent statistics and the asymmetry is relatively independent of $\eta$, integrating over $\eta$ will reduce the uncertainty by a factor 2 on the measurement.

\subsection{Sullivan TCS at an Electron-Ion Collider}

\begin{figure*}
\includegraphics[width=\linewidth]{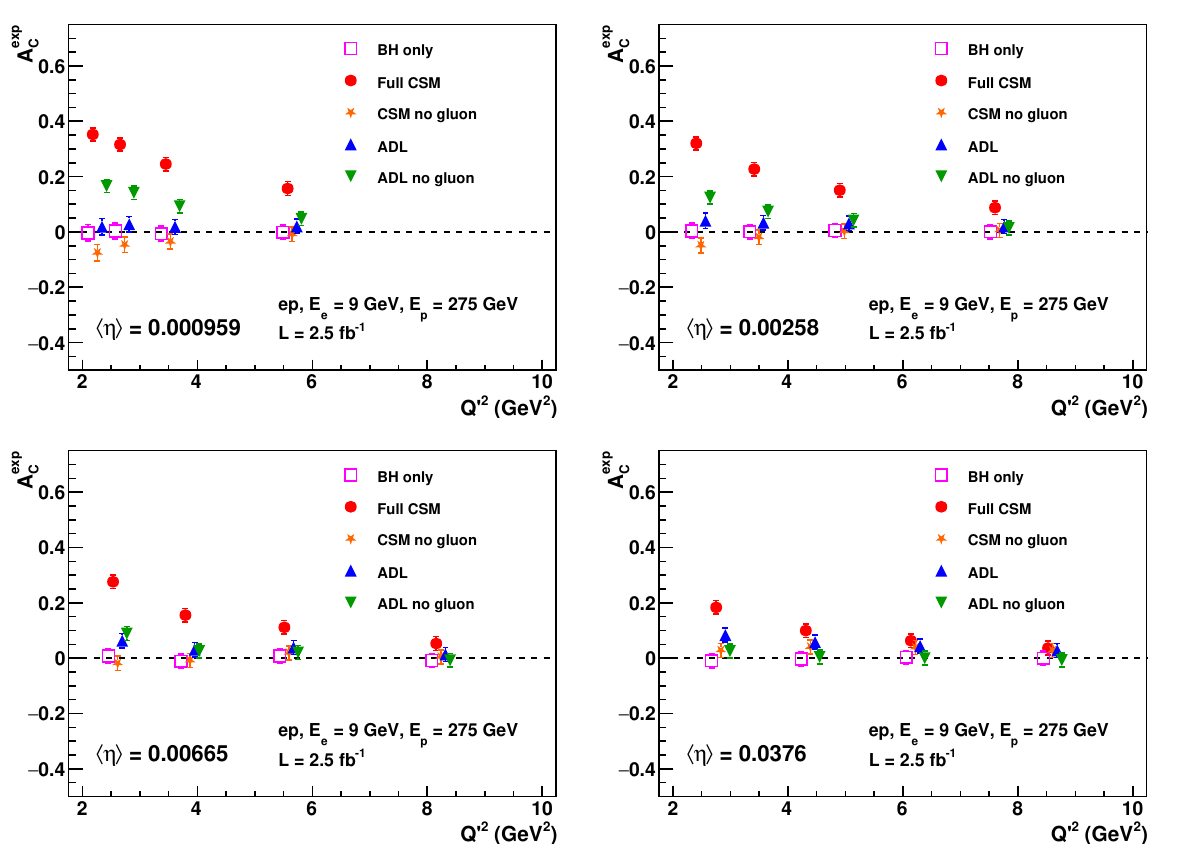}
\caption{\label{fig:EIC_AFB_QP2} A$^{exp}_{C}$ as a function of $Q'^2$ for four bins in $\eta$.}
\end{figure*}

The future Electron-Ion Collider (EIC) located at the Brookhaven national lab will collide a longitudinally polarized electron beam with a 275~GeV transversely polarized proton beam. The accumulated luminosity over a year is expected to reach 2.5~fb$^{-1}$ for the first year and will be used as our reference luminosity in the following study. 
\begin{figure}[!h]
\includegraphics[width=\linewidth]{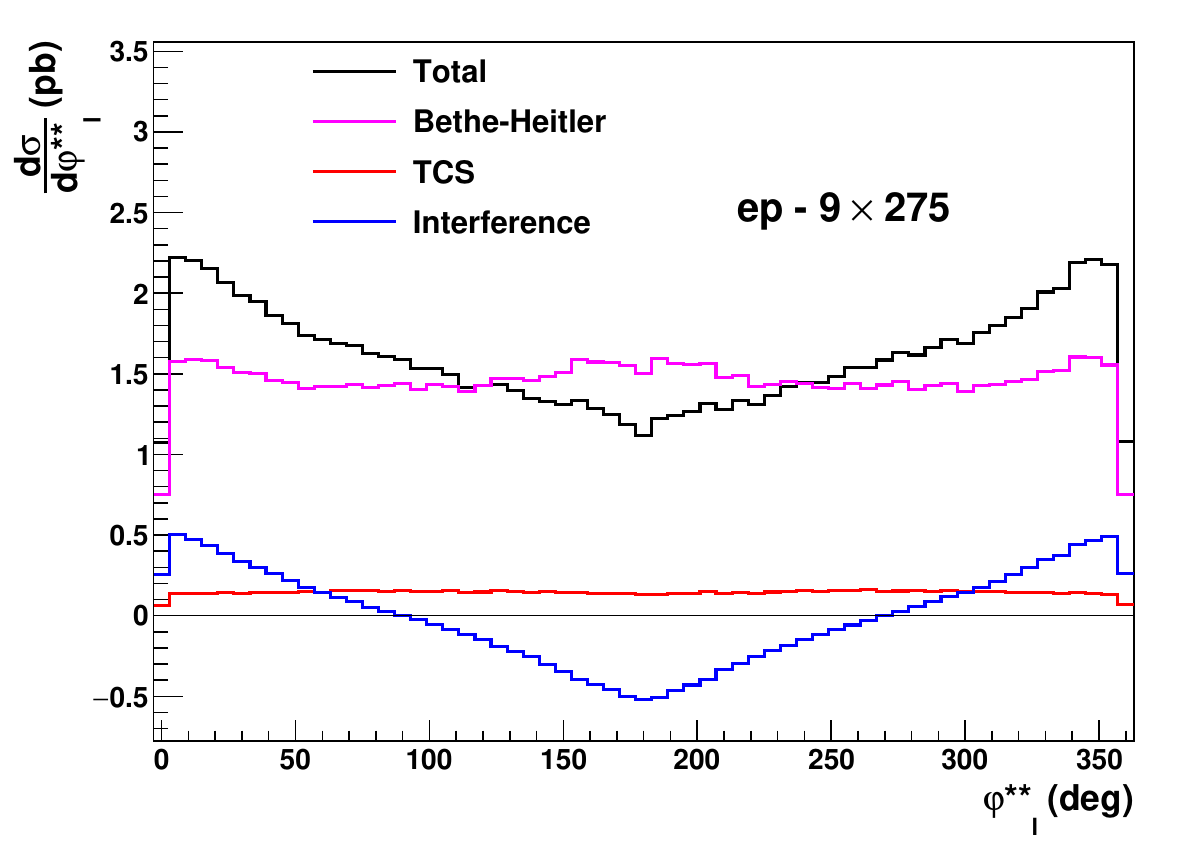}\\
\includegraphics[width=\linewidth]{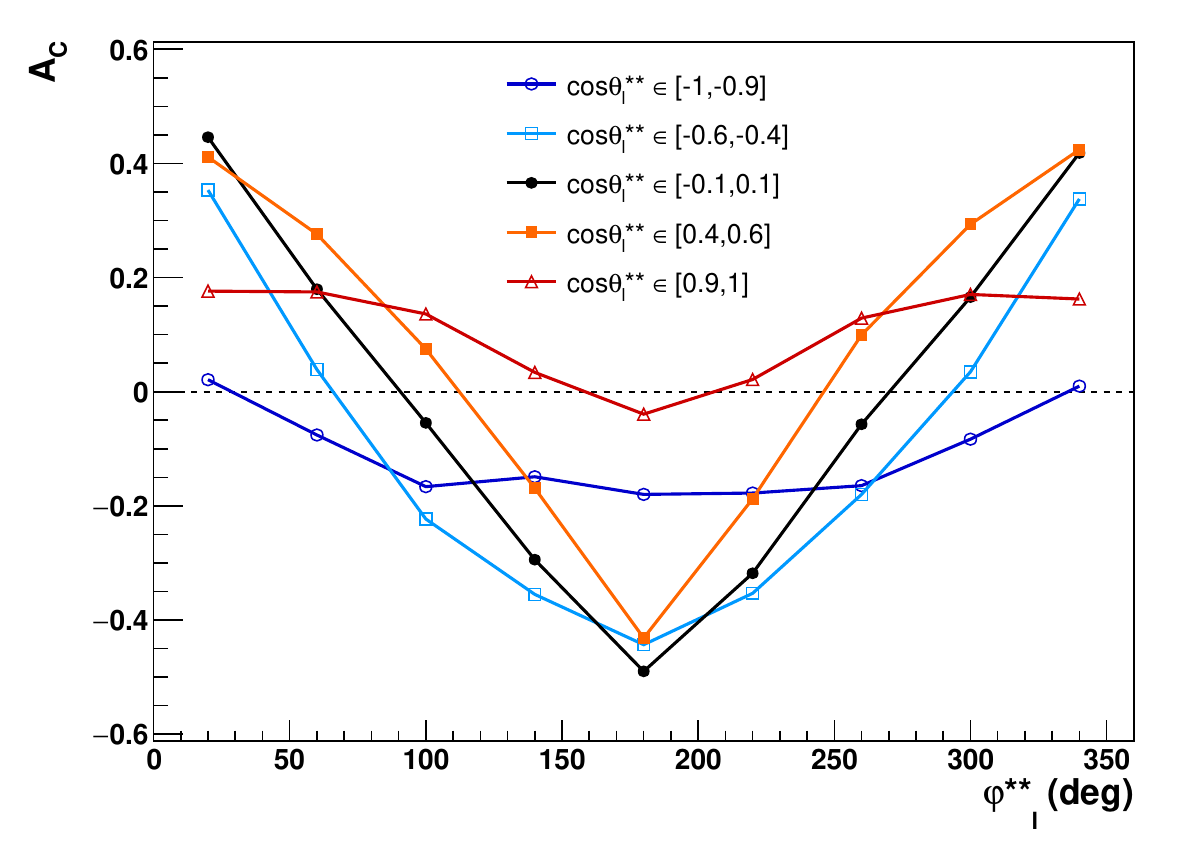}
\caption{\label{fig:ePIC_XS_AFB} Differential cross section in $\varphi^{**}_\ell$ (top) for e$\times$p=9$\times$275~GeV$^2$ and associated $A_{C}\left(\cos \theta^{**}_\ell, \varphi^{**}_\ell\right)$ for various $\cos \theta^{**}_\ell$ based on CSM model.}
\end{figure}
Figure~\ref{fig:ePIC_XS_AFB} displays the $\varphi^{**}_\ell$-differential cross section with the different terms using the CSM model. The squared TCS amplitude represents 10\% of the total cross section and the interference reaches approximately 30\% at $\varphi^{**}_\ell=$ 0, 180 or 360$^\circ$ in spite of the integration over $\cos \theta^{**}_\ell$.     
Although the virtual photon flux considerably reduces the total cross section compared to a real photon beam, approximately 20000 Sullivan TCS events are expected just after the first year of data taking. This relatively large number of events results from the large phase space accessible with EIC without considering the ePIC detector acceptance. Figure~\ref{fig:EIC_AFB_QP2} shows the $Q'^2$-dependence of $A_{C}$ in for 4 $\eta$-bins. CSM and ADL predict much different values for the charge asymmetry, between 0 and 0.1 for ADL across the whole phase space whereas it may reach up to 0.35 with CSM model. This difference is an evidence of the different gluon content of the pion between the two models, whose importance is revealed by comparing each model with its gluon-free counterpart. As the gluons gets fewer as $\eta$ increases, all four predictions seem to tend toward the same value being 0.05 as shown in the GlueX section. 

\begin{figure*}
\includegraphics[width=0.49\linewidth]{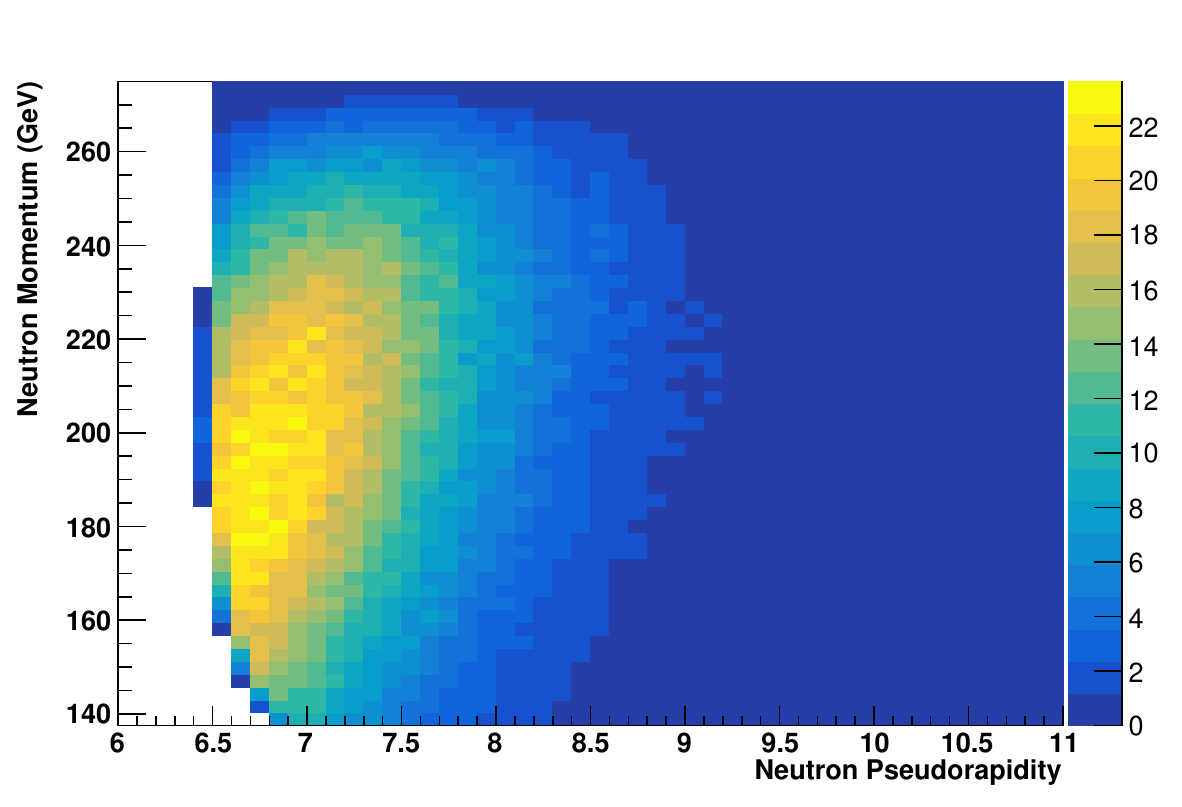}
\includegraphics[width=0.49\linewidth]{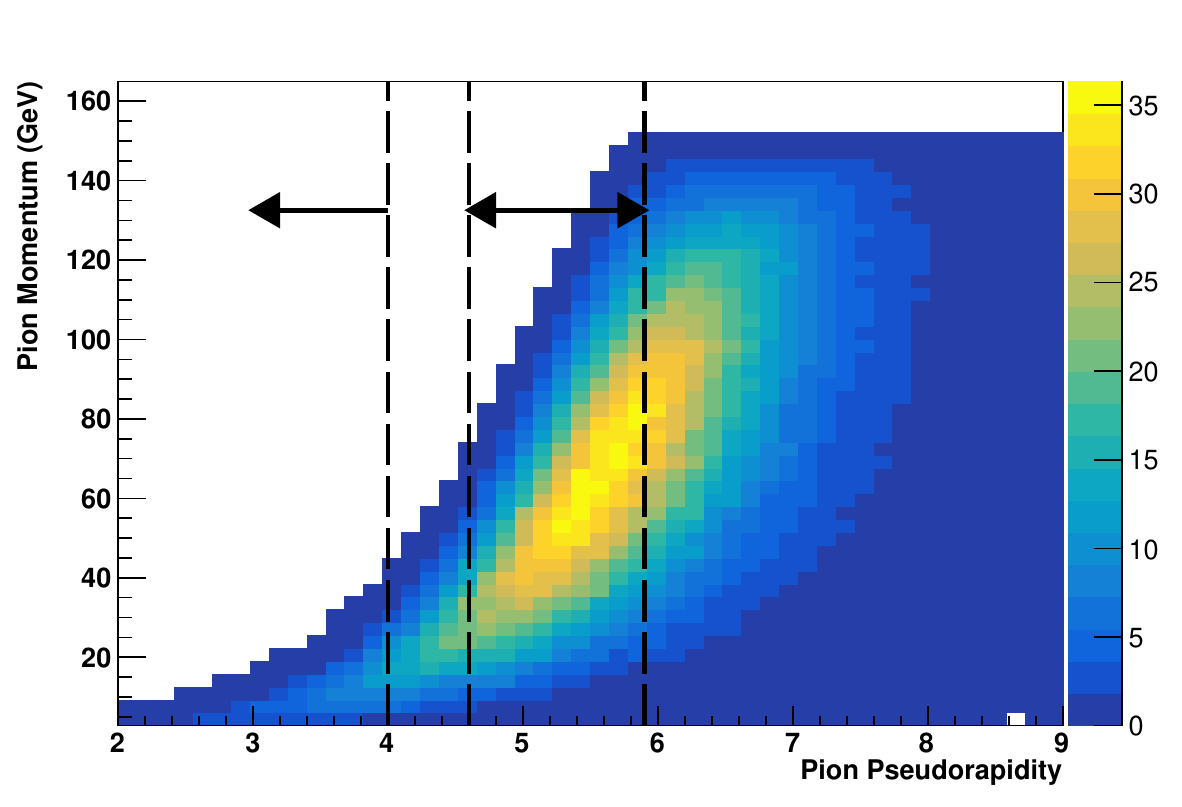}\\
\includegraphics[width=0.49\linewidth]{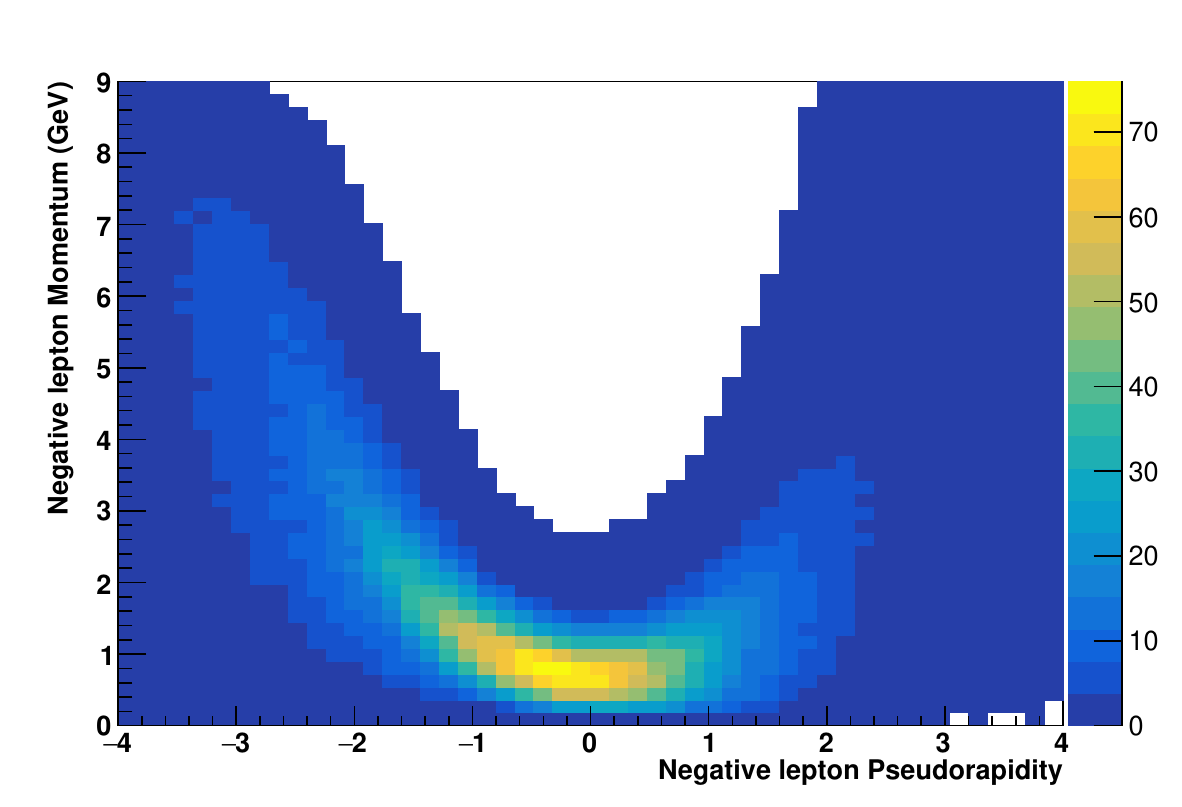}
\includegraphics[width=0.49\linewidth]{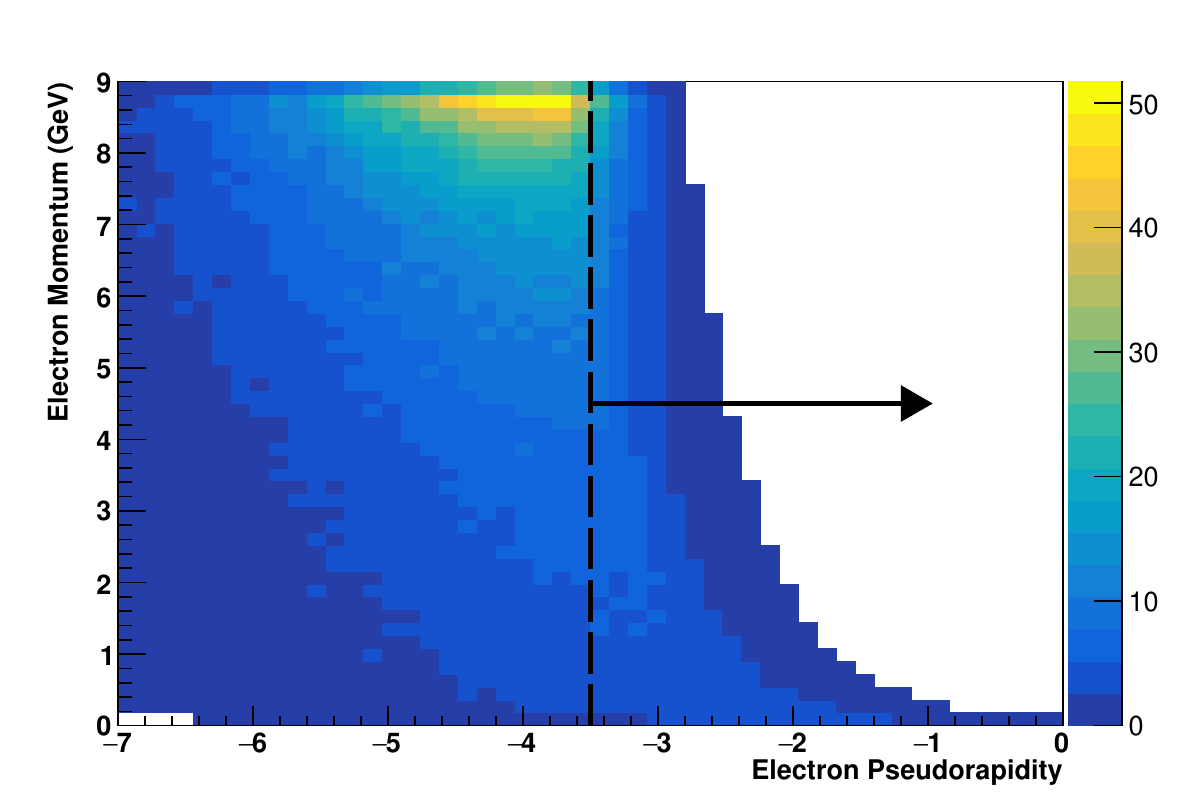}
\caption{\label{fig:EICParticles} 2D-distributions of momentum and pseudo-rapidity for spectator neutron (top left), recoil pion (top right), leptons (bottom left) and scattered electron (bottom right) in ePIC for 9$\times$275~GeV$^2$. Arrows and lines indicate the acceptance of the future ePIC detector at EIC.}
\end{figure*}

Although the ePIC detector is quasi-hermetic, the irradiating electron for the \emph{quasi-real} Sullivan TCS is expected at a pseudo-rapidity no longer covered by the ePIC detector design as shown in Fig.~\ref{fig:EICParticles}: The latter detects electron down to -3.5 in pseudo-rapidity whereas most of events are around -4. Most of the recoil pions are expected with pseudo-rapidity between 4.6 and 5.9 covered by the B0 spectrometer. Finally the neutron and both leptons will respectively be detected in the Zero-Degree Calorimeter and ePIC central part without any limitation. 

\begin{figure}[!h]
\includegraphics[width=\linewidth]{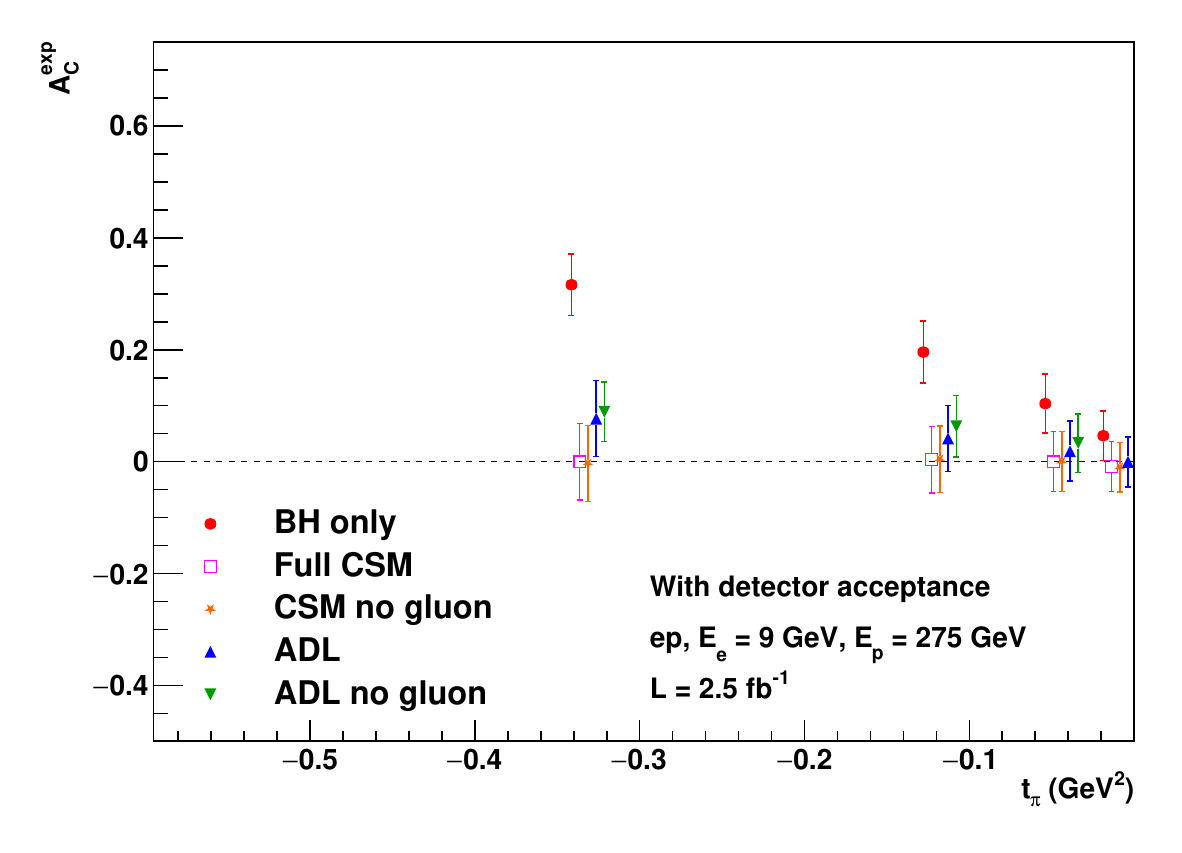}
\caption{\label{fig:EIC_tpi_acc} Predictions for A$_{C}$ with acceptance cuts for the scattered electron and the recoil pion, with statistical uncertainties for $\mathcal{L}=$2.5~fb$^{-1}$.}
\end{figure}

Including these limitations of the detector design in the Monte-Carlo simulation, the statistics dramatically decrease. Figure~\ref{fig:EIC_tpi_acc} shows an example of $t_\pi$-dependence of the charge asymmetry including ePIC geometrical acceptance using a luminosity of 2.5~fb$^{-1}$ expected over year 1 of EIC. With EIC accumulating years of operation and simultaneously increasing the instantaneous luminosity, it is certain that Sullivan TCS will be observed and offer complementary access to GPDs along with Sullivan DVCS.  

\begin{figure}[!h]
\includegraphics[width=\linewidth]{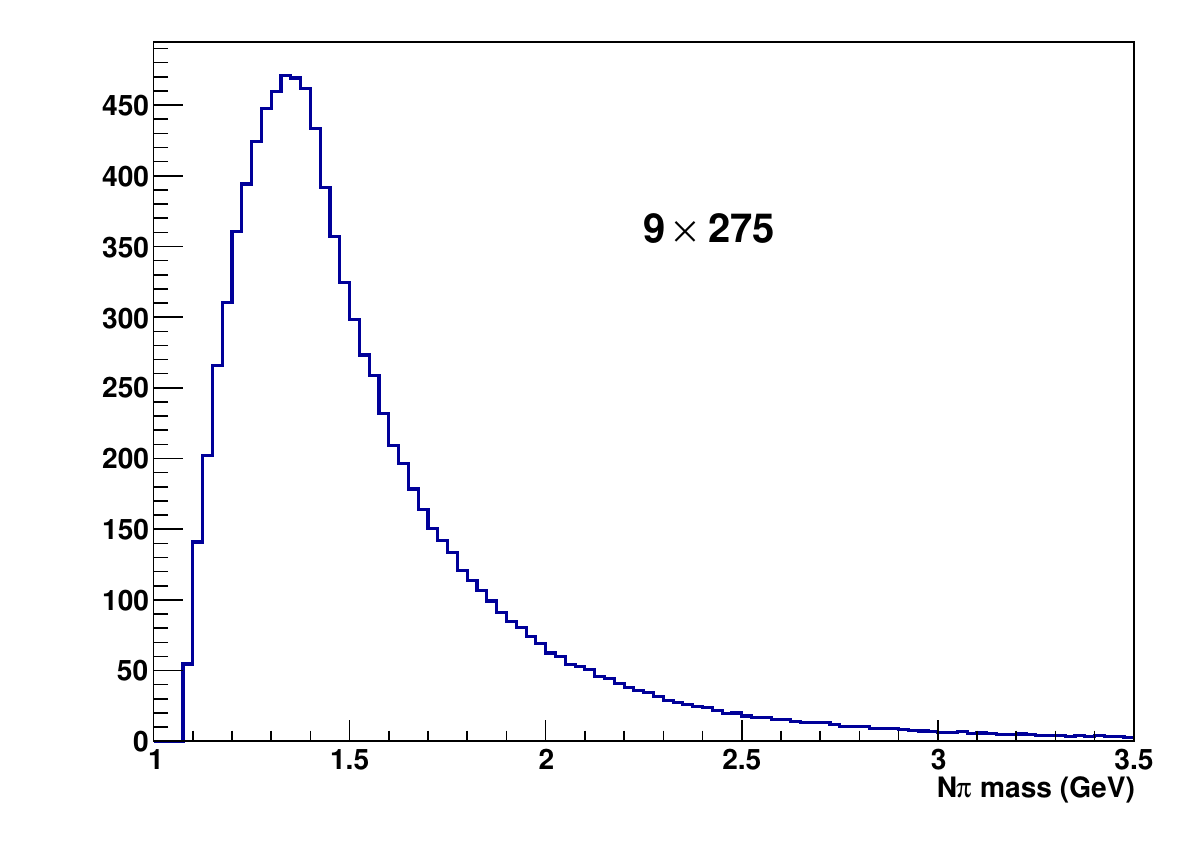}
\caption{\label{fig:EIC_Npi} Invariant mass distribution for the n$\pi$-system in the final state corresponding to $\mathcal{L}=$2.5~fb$^{-1}$.}
\end{figure}

Finally, 
despite
the large beam energies, a significant fraction of the Sullivan TCS statistics overlaps with the nucleon resonance region, as seen in Fig.~\ref{fig:EIC_Npi}. 
The extension  of the transition GPD framework developed for DVCS in the first and second $\pi N$ resonance regions in 
Ref.~\cite{Semenov-Tian-Shansky:2023bsy} to the timelike regime would provide a basis for a unified theoretical description that coherently incorporates both the Sullivan and nucleon-to-resonance TCS amplitudes.
Such a framework would be particularly valuable for the EIC experimental program, allowing for an unambiguous disentanglement of the partonic structure of the pion and that encoded in nucleon-to-resonance transitions.

\section{Conclusions and Outlook}
\label{Conclusions}
We have evaluated timelike Compton scattering observables when the struck hadron  is a quasi real charged pion emitted from a nucleon, and the scattering amplitude has a Bethe-Heitler contribution interfering with a collinear QCD factorized contribution sensitive to the chiral-even generalized quark distribution. While it is clear that such a Sullivan mechanism is not dominant when the pion is far off-shell, it is difficult to quantify its importance for small values of the momentum transfer $-t$. Indeed, other mechanisms such as those discussed in \cite{Son:2024uxa} must contribute when the invariant mass of the final $n \pi$ pair is in the resonance region. A possible, but not unambiguous test, is the absence of any nucleon target transverse spin asymmetry effect in the Sullivan process since quasi real pion emission is likely to be transverse nucleon spin independent. In the same way, the absence of  initial linear photon polarization effects~\cite{Goritschnig:2014eba} is characteristic of a spin-$0$ target. Because the EIC will deliver transversely polarized proton beams, the validity of the one-pion-exchange approximation can, and should, be checked experimentally before any future $ep \to e\, n\, \pi^+ \ell^+ \ell^-$ measurement is interpreted in terms of pion generalized parton distributions.

Going further in the signature of Sullivan process remains an open question. We see two roads that may help clarify the situation.
\begin{itemize}
    \item The confrontation of the pion GPD extracted from both DVCS and TCS studies described in the Sullivan process with lattice results.
    \item The complete understanding of the relation between meson GPDs and their crossed partners, the di-pion generalized distribution amplitudes (GDAs) which enter the amplitude of two meson production~\cite{Diehl:1998dk,Polyakov:1998ze,Diehl:2000uv,Kumano:2017lhr}
\end{itemize}
We now understand that an experimental access exists at medium and higher energy electron beam experiments, to both DVCS and TCS reactions described as occurring on a quasi-real pion. This promising window on the quark and gluon structure of mesons needs to be further explored. 
\begin{acknowledgments}
We thank Victor Martinez-Fernandez, C\'edric Mezrag, Jose-Manuel Morgado Ch\'avez, Sangyeong Son, Pawel Sznajder, Lech Szymanowski, Jakub Wagner for useful discussions.

M. Defurne was supported by the Royal Society Wolfson visiting fellowship RSWVF\textbackslash R3\textbackslash 253023 at the University of Glasgow. 
\end{acknowledgments}

\newpage

\appendix

\section{Kinematical formulas}
\label{App_A}

In this Appendix we bring a summary of the invariant phase space and kinematical formulas
for the $2 \to 4$ scattering reaction (\ref{Sullivan_process}).

\subsection{ Invariant phase space}
\label{App_A1}

For the $n$-body phase space we employ the convention of Ref.~\cite{Byckling1973}:
\be
d R_n\left(P ;\left\{p_i\right\}\right)= \delta^{(4)}\left(P-\sum_{i=1}^n p_i\right) \prod_{i=1}^n \frac{d^3 p_i}{ 2 E_i}.
\ee
Assuming the Sullivan-type reaction mechanism 
of Fig.~\ref{Fig_Sullivan_mech},
the phase space of the reaction
(\ref{Sullivan_process}) 
can be factorized into sequential 2-body blocks
corresponding to $\gamma p \to n (\gamma \pi^+ )$,
$\gamma \pi^+ \to \gamma^* \pi^+$
and $ \gamma^* \to \ell \bar{\ell}$ subprocesses:
\begin{eqnarray}
&& d R_4(p_{\gamma p}; p'_N, p'_\pi, k_\ell, k_{\bar{\ell}})=d s_\pi   d Q'^2  \nonumber \\
&&
\times 
d R_2\left(p_{\gamma p} ; p'_N, p_{ \gamma \pi} \right)  
d R_2\left(p_{ \gamma \pi} ; p'_\pi, q' \right)  
d R_2\left(q' ; k_\ell, k_{\bar{\ell}}\right), \nn
\\ &&
\end{eqnarray}
with $s_\pi=(p_\pi+q)^2$ and $Q'^2=(k_\ell+k_{\bar{\ell}})^2$.

The  $\gamma p \to n (\gamma \pi^+ )$
subprocess is addressed in the $\gamma p$ center-of-momentum system (CMS). The $z$-axis is chosen along the direction of $\gamma$.
Then, using the standard formulas, 
\be
d R_2\left(p_{\gamma p} ; p'_N, p_{ \gamma \pi} \right) = \frac{dt \, d \phi_n}{4 \lambda^{1/2}(W^2,m_N^2,0)},
\label{eq:1Lambda}
\ee
where 
$\phi_n$ 
is the azimuthal angle of the produced neutron, and
\be
\lambda(x,y,z) \equiv x^2+y^2+z^2 -2xy - 2xz - 2yz.
\label{TriangLambda}
\ee
is the Källén  triangular function.
In the $(t,\,s_\pi)$-plane the kinematical range
of the reaction (\ref{Sullivan_process}) is given by the Chew-Low plot with 
$s_\pi$ varying in the range
\be
\left(m_\pi+2 m_\ell \right)^2 \leq s_\pi \leq\left(W-m_N\right)^2.
\label{Range_s_pi}
\ee
For fixed $W^2$ and $s_\pi$, the $t$-range is given by $$t^-(W^2,s_\pi) \le t \le t^+(W^2,s_\pi),$$
where
\begin{multline}
  t^{\pm}(W^2,s_\pi) = 2m_N^2 - \frac{1}{2 W^2} \biggl[ (W^2+m_N^2)(W^2+m_N^2-s_\pi) \\
  \mp \lambda^{1/2}(W^2, m_N^2,0) \, \lambda^{1/2}(W^2, m_N^2, s_\pi) \biggr] .
\label{Range_t}
\end{multline}

The hard subprocess,
$\gamma \pi \to \gamma^* \pi'$,  is described in the $\gamma \pi$ CMS providing
\be
d R_2\left(p_{ \gamma \pi} ; p'_\pi, q'\right)=\frac{\lambda^{1 / 2}\left(s_\pi, Q'^2, m_\pi^2 \right)}{8 s_\pi} d \Omega_\pi^{*} 
\label{R2_gamma_pi}
\ee
where $d \Omega_\pi^{*} \equiv d \cos \theta_\pi^* d \phi_\pi^*$ is the solid angle of the produced pion in 
the $\gamma \pi$ CMS.
The invariant mass region in $s_\pi$ is given by 
(\ref{Range_s_pi}).
We also can rewrite 
(\ref{R2_gamma_pi}) 
through the invariant momentum transfers of the $t$- and $u$- channels:
\be
d R_2\left(p_{ \gamma \pi} ; p'_\pi, q'\right)= 
\frac{dt_\pi d\phi^*_\pi}{4 \lambda^{1/2}(s_\pi,0,t)}, 
\label{eq:2lambda}
\ee
where 
$t_{\pi }^- \le  t_\pi \le t_{\pi}^+$, 
with
\begin{multline}
  t_\pi^\pm = t + m_\pi^2 - \frac{1}{2 s_\pi} \biggl\{ (s_\pi + t
  )(s_\pi + m_\pi^2 - Q'^2) \\
  \mp \lambda^{1/2}(s_\pi, t, 0) \, \lambda^{1/2}(s_\pi, m_\pi^2, Q'^2) \biggr\} .
\label{t_pi_threshold}
\end{multline}
Equivalently,
\be
d R_2\left(p_{ \gamma \pi} ; p'_\pi, q'\right)= 
\frac{du_\pi d\phi^*_\pi}{4 \lambda^{1/2}(s_\pi,0,t)},
\label{eq:3lambda}
\ee
where $u_{\pi }^- \le  u_\pi \le u_{\pi}^+$ with
\begin{multline}
u_\pi^\pm=
t+Q'^2-\frac{1}{2 s_\pi}\biggl\{ (s_\pi+t
)(s_\pi+Q'^2-m_\pi^2)\\ \mp 
  \lambda^{1 / 2}(s_\pi, t, 0) \lambda^{1 / 2}(s_\pi, m_\pi^2, Q'^2)\biggr\}.
  \label{u_pi_threshold}
\end{multline}

Note that $t_\pi=t_\pi^-$ corresponds to near-forward pion production in the $\gamma \pi$ CMS, while  $u_\pi=u_\pi^-$
corresponds to near-backward pion production in the $\gamma \pi$ CMS. It is also straightforward to check that 
\be
t_\pi^++u_\pi^-=t_\pi^-+u_\pi^+=t+m_\pi^2+Q'^2-s_\pi,
\ee
as it should be from (\ref{Mand}).

Finally, the production of the lepton pair is addressed within the $\bar{\ell} \ell$ CMS:
\be
d R_2\left(q' ; k_\ell, k_{\bar{\ell}}\right)=\frac{\lambda^{1 / 2}\left(Q'^2, m_\ell^2, m_\ell^2\right)}{8 Q'^2} d \Omega_\ell^{**}
\ee
where $d \Omega_\ell^{**} \equiv d \cos \theta_\ell^{**} d \varphi_\ell^{**}$ is the solid angle of the produced lepton in 
the $\bar{\ell} \ell$ CMS. The $Q'^2$ varies in the range
\be
4 m_\ell^2 \leq Q'^2 \leq\left(\sqrt{s_\pi}-m_\pi\right)^2.
\ee

Thus, the fully integrated phase space measure for the $2 \to 4$ reaction (\ref{Sullivan_process}) reads:
\begin{widetext}
\be
R_4(W^2)= && \int_{\left(m_\pi+2m_\ell\right)^2}^{\left(W-m_N\right)^2} d s_\pi \int_{4 m_\ell^2}^{\left(\sqrt{s_\pi}-m_\pi\right)^2} d Q'^2 \int_{t^{-}\left(W^2, s_\pi\right)}^{t^{+}\left(W^2, s_\pi\right)} d t \int_0^{2 \pi} d \phi_n \int d \Omega_\pi^{*} \int d \Omega_\ell^{**} \frac{1}{4 \lambda^{1 / 2}\left(W^2, m_N^2,0\right)} \nn \\ && \times \frac{\lambda^{1 / 2}\left(s_\pi, Q'^2, m_\pi^2\right)}{8 s_\pi} \frac{\lambda^{1 / 2}\left( Q'^2, m_\ell^2, m_\ell^2\right)}{8 Q'^2}.
\ee
\end{widetext}

\section{Relevant momenta in the lepton pair CMS}
\label{App_B}

We also provide explicit expressions for the relevant momenta in the lepton-pair CMS. These are obtained by first rotating the coordinate system in the 
$\gamma\pi$ CMS so that the $z'$ axis is aligned with $\vec q'$, and then performing a Lorentz boost along this axis with velocity $\frac{\lambda^{1/2}(s_\pi,Q'^2,m_\pi^2)}{s_\pi+Q'^2-m_\pi^2}$.
In the resulting lepton-pair CMS, the $z''$ axis is chosen to point in the direction opposite to the pion three-momentum, $-\vec p_\pi'$, as illustrated in Fig.~\ref{fig:KinBoost}.

This brings $q'$ into the rest frame 
\be
q'= \left(Q',0,0,0 \right);
\ee
and the other relevant momenta read 
\be
q= \begin{pmatrix}
\frac{ (s_\pi-t) (s_\pi+Q'^2-m_\pi^2)-(s_\pi-t) \lambda^{1/2}(s_\pi,Q'^2,m_\pi^2) \cos \theta_{\pi}^*}{4 Q' s_\pi} 
\\
- \frac{(s_\pi-t)}{2 \sqrt{s_\pi}} \sin \theta_{\pi}^*
\\
0 \\
  \frac{ (s_\pi-t) (s_\pi+Q'^2-m_\pi^2)\cos \theta_{\rm \pi}^*-(s_\pi-t) \lambda^{1/2}(s_\pi,Q'^2,m_\pi^2) }{4 Q's_\pi}
\end{pmatrix}; \nn \\
\label{eq:qvirt}
\ee
\be
p_\pi= \begin{pmatrix}
 \frac{ (s_\pi+t)(s_\pi+Q'^2-m_\pi^2)+(s_\pi-t)\lambda^{1/2}(s_\pi,Q'^2,m_\pi^2) \cos \theta_{\rm \pi}^*)}{4 Q' s_\pi} 
\\
 \frac{ (s_\pi-t)}{2 \sqrt{s_\pi}} \sin \theta_{\rm \pi}^*
\\
0 \\
 \frac{ -(s_\pi-t)(s_\pi+Q'^2-m_\pi^2)\cos \theta_{\rm \pi}^*-(s_\pi+t)\lambda^{1/2}(s_\pi,Q'^2,m_\pi^2) }{4 Q's_\pi}
\end{pmatrix}; \nn \\
\label{eq:pvirt}
\ee
and
\be
 \ \ \ 
p'_\pi= \begin{pmatrix}
\frac{s_\pi-Q'^2-m_\pi^2}{2 Q'}
\\
 0
\\
0 \\
- \frac{\lambda^{1/2}(s_\pi,Q'^2,m_\pi^2)}{2 Q'}
\end{pmatrix}. \nonumber \\
\ee
In order to describe the production of a lepton pair, we introduce the polar, $\theta_\ell^{**}$, and azimuthal, $\varphi_\ell^{**}$, lepton angles and employ the
following parametrization of leptonic momenta $k_\ell$, $k_{\bar{\ell}}$:
\be
&&
k_\ell=
\begin{pmatrix}
\frac{Q'}{2} \\
\frac{Q'}{2} \beta \sin \theta_\ell^{**} \cos \varphi_\ell^{**} \\
\frac{Q'}{2} \beta \sin \theta_\ell^{**} \sin \varphi_\ell^{**} \\ \frac{Q'}{2} \beta \cos \theta_\ell^{**}
\end{pmatrix}
\nn \\ &&
k_{\bar{\ell}}=
\begin{pmatrix}
\frac{Q'}{2} \\
-\frac{Q'}{2} \beta \sin \theta_\ell^{**} \cos \varphi_\ell^{**} \\
-\frac{Q'}{2} \beta \sin \theta_\ell^{**} \sin \varphi_\ell^{**} \\ 
-\frac{Q'}{2} \beta \cos \theta_\ell^{**}
\end{pmatrix}, \nn \\ &&
\label{Param_k_ell}
\ee
where
\be
\beta= \sqrt{1- \frac{4 m_\ell^2}{Q'^2}}
\ee
is the lepton velocity. 

We also present explicit expressions for useful products of momenta, cf. Eq.~(15) of Ref.~\cite{Berger:2001xd}:
\be
a=2(k_\ell-k_{\bar{\ell}}) \cdot p'_\pi= \beta \lambda^{1/2}(s_\pi, Q'^2,m_\pi^2) \cos \theta_\ell^{**};
\label{Def_a}
\ee
{
and
\begin{widetext}
\be
&&
b=2 (k_\ell-k_{\bar{\ell}}) \cdot (p_\pi-p_\pi')\nn \\ && = \beta \frac{1}{\lambda^{1/2}(s_\pi, Q'^2,m_\pi^2)}
\Big[ \left\{  
Q'^2(s_\pi -Q'^2-2t+t_\pi+m_\pi^2)+t_\pi(s_\pi-m_\pi^2)
\right\} \cos \theta_\ell^{**} - 2(s_\pi-t) Q' |\Delta_{\pi T}| \cos \varphi_\ell^{**} \sin \theta_\ell^{**} \Big], \nn \\ &&
\label{Def_b}
\ee
where we used (\ref{Expr_sin}) to express $\sin \theta_{\pi}^*$ and (\ref{Expr_cos}) to express
$\cos \theta_{\pi}^*$ through the invariant $t_\pi$.
\end{widetext}


\section{Bethe-Heitler traces}
\label{App_BH_traces}
In this Appendix we bring the explicit expressions for
the Dirac traces occurring in the calculation of the BH amplitude squared, Eq.~(\ref{A_BH_squared}).

Namely,
\begin{widetext}
\be
&&
T_{11}= {\rm Tr} \left\{ (\hat{k}_\ell+m_\ell) \gamma^\nu (\hat{L}_1 +m_\ell)\hat{P}_\pi (\hat{k}_{\bar{\ell}}-m_\ell) \hat{P}_\pi (\hat{L}_1  + m_\ell)\gamma_\nu\right\} \nn \\ &&
=-8 P^2_\pi L_1^2 k_{\ell} \cdot k_{\bar{\ell}}+16 P^2_\pi(L_1 \cdot k_{\ell})\left(L_1 \cdot k_{\bar{\ell}}\right)-32(P_\pi \cdot L_1)\left(P_\pi \cdot k_{\bar{\ell}}\right)(L_1 \cdot k_{\ell})+16(P_\pi \cdot k)\left(P_\pi \cdot k_{\bar{\ell}}\right) L_1^2  \nn \\ &&
{-16 m_\ell^2 (P_\pi \cdot k_{\ell}) (P_\pi \cdot k_{\bar{\ell}})+ 8 m_\ell^2 P_\pi^2 (k_{\ell} \cdot k_{\bar{\ell}})+16 m_\ell^2 P_\pi^2(k_{\ell} \cdot L_1)+64m_\ell^2(k_{\bar{\ell}} \cdot P_\pi)(P_\pi \cdot L_1)} \nn \\ &&
{-32 m_\ell^2 P_\pi^2 (k_{\bar{\ell}} \cdot L_1)-16 m_\ell^2 L_1^2 P_\pi^2-16 m_\ell^4 P_\pi^2;}
\label{Def_T11}
\ee
\be
&&
T_{22}= {\rm Tr} \left\{ (\hat{k} +m_\ell)  \hat{P}_\pi  (\hat{L}_2+m_\ell)
\gamma^\nu  
(\hat{k}'-m_\ell)  \gamma_\nu (\hat{L}_2 +m_\ell)\hat{P}_\pi  \right\} \nn \\ &&
= -8 P_\pi^2 L_2^2 k_{\ell} \cdot k_{\bar{\ell}}+16 P_\pi^2(L_2 \cdot k_{\ell})\left(L_2 \cdot k_{\bar{\ell}}\right)-32(P_\pi \cdot L_2)(P_\pi \cdot k_{\ell})\left(L_2 \cdot k_{\bar{\ell}}\right)+16(P_\pi \cdot k_{\ell})\left(P_\pi \cdot k_{\bar{\ell}}\right) L_2^2
\nn \\ &&
{-16 m_\ell^2 (P_\pi \cdot k_{\ell}) (P_\pi \cdot k_{\bar{\ell}})+ 8 m_\ell^2 P_\pi^2 (k_{\ell} \cdot k_{\bar{\ell}})-16 m_\ell^2 P_\pi^2 (k_{\bar{\ell}}\cdot L_2)-64m_\ell^2 (k_{\ell} \cdot P_\pi ) (P_\pi \cdot L_2)} \nn \\ && 
{+32 m_\ell^2 P_\pi^2 (L_2 \cdot k_{\ell})-16m_\ell^2 L_2^2 P_\pi^2-16 m_\ell^4 P_\pi^2};
\label{Def_T22}
\ee
\be
&&
T_{12}= {\rm Tr} \left\{ (\hat{k}_\ell + m_\ell) \gamma^\nu ( \hat{L}_1+m_\ell) \hat{P}_\pi
(\hat{k}_{\bar{\ell}}-m_\ell) \gamma_\nu  (\hat{L}_2 +m_\ell)\hat{P}_\pi \right\} \nn \\ && =T_{21}=
{\rm Tr} \left\{ (\hat{k}_\ell+ m_\ell) \hat{P}_\pi (\hat{L}_2 +m_\ell)\gamma^\nu   
(\hat{k}_{\bar{\ell}} -m_\ell) \hat{P}_\pi  (\hat{L}_1+m_\ell) \gamma_\nu  \right\} \nn \\ &&
 =-8 P^2_\pi (L_1 \cdot L_2) \left(k_{\ell} \cdot k_{\bar{\ell}}\right)+8 P_\pi^2(L_1 \cdot k_{\ell})\left(L_2 \cdot k_{\bar{\ell}}\right)-8 P^2_\pi\left(L_1 \cdot k_{\bar{\ell}}\right)(L_2 \cdot k_{\ell}) 
 -16(P_\pi \cdot L_1)(P_\pi \cdot k_{\ell})\left(L_2 \cdot k_{\bar{\ell}}\right) \nn \\ && +16(P_\pi \cdot L_1)\left(P_\pi \cdot k_{\bar{\ell}}\right)(L_2 \cdot k_{\ell}) 
 +16(P_\pi \cdot L_2)(P_\pi \cdot k_{\ell})\left(L_1 \cdot k_{\bar{\ell}}\right)-16(P_\pi \cdot L_2)\left(P_\pi \cdot k_{\bar{\ell}}\right)(L_1 \cdot k_{\ell}) \nn \\ &&
 +16 m_\ell^2 (P_\pi \cdot k_{\ell}) (P_\pi \cdot k_{\bar{\ell}})
 -16 m_\ell^2 (P_\pi \cdot k_{\ell}) (P_\pi \cdot L_1)
 +16 m_\ell^2 (P_\pi \cdot k_{\ell}) (P_\pi \cdot L_2)
 -8 m_\ell^2 P_\pi^2 (L_2 \cdot k_{\ell})
 \nn \\ &&
 {
 -16 m_\ell^2 (P_\pi \cdot k_{\bar{\ell}})(P_\pi \cdot L_1)
 +8 m_\ell^2 P_\pi^2 (L_1 \cdot k_{\bar{\ell}})
 +16 m_\ell^2 (P_\pi \cdot k_{\bar{\ell}})(P_\pi \cdot L_2)
 -16 m_\ell^2 (P_\pi \cdot L_1) (P_\pi \cdot L_2) +8 m_\ell^4 P_\pi^2
 }, \nn \\ &&
 \label{Def_T12}
\ee
with the relevant momenta defined in Eq.~(\ref{Def_momenta_BH}).
\end{widetext}


The scalar products of momenta occurring in  Eqs.~(\ref{Def_T11})-(\ref{Def_T12}) can be expressed through the
combinations (\ref{Def_a}), (\ref{Def_b}):
\be
&&
P_\pi^2=2 m_\pi^2+2 t-t_\pi; \nn 
\\ &&
(L_1 \cdot k_{\ell})= \frac{t_\pi+(b+4m_\ell^2-Q'^2)}{4};\nn \\ &&
(L_1 \cdot k_{\bar{\ell}})= \frac{t_\pi-(b+4m_\ell^2-Q'^2)}{4}; \nn \\ &&
(L_2 \cdot k_{\ell})= \frac{-t_\pi-(b-4m_\ell^2+Q'^2)}{4};\nn \\ &&
(L_2 \cdot k_{\bar{\ell}})= \frac{-t_\pi+(b-4m_\ell^2+Q'^2)}{4}; \nn \\ &&
(P_\pi \cdot k_{\ell})= \frac{(-2 m_\pi^2-Q'^2+2 s_\pi+
t_\pi)+(b+2 a)}{4}; \nn \\ &&
(P_\pi \cdot k_{\bar{\ell}})= \frac{(-2 m_\pi^2-Q'^2+2 s_\pi+
t_\pi)-(b+2 a)}{4}; \nn \\ &&
(  P_\pi \cdot L_1)= \frac{-(2 m_\pi^2-Q'^2
+2 s_\pi-4 t+t_\pi)+(b+2a)}{4}; \nn \\ &&
( P_\pi \cdot L_2 )= \frac{(2 m_\pi^2-Q'^2
+2 s_\pi-4 t+t_\pi)+(b+2a)}{4}; \nn \\ &&
(L_1 \cdot L_2)=m_\ell^2- \frac{t_\pi}{2}; \nn \\ &&
k_{\ell} \cdot k_{\bar{\ell}} = -m_\ell^2+\frac{Q'^2}{2}.
\label{Useful_inv}
\ee


\bibliography{Sulbibliography}

\end{document}